\documentclass[a4paper,oneside,reqno]{amsart}

\usepackage[T1]{fontenc}
\usepackage[utf8]{inputenc}
\usepackage[english]{babel}
\usepackage[osf,sc]{mathpazo}
\usepackage{eucal}
\normalfont

\usepackage{fullpage}
\usepackage{tabularx,booktabs,multirow}
\usepackage{caption,subcaption}
\usepackage{wrapfig}
\usepackage[dvipsnames]{xcolor}
\usepackage{hyperref}
\usepackage{enumitem}
\usepackage{booktabs}
\newtheorem{introtheorem}{Theorem}

\hypersetup{
	colorlinks=true,
	linktocpage=true,
	pdfstartpage=1,
	pdfstartview=FitV,
	breaklinks=true,
	pdfpagemode=UseNone,
	pageanchor=true,
	pdfpagemode=UseOutlines,
	plainpages=false,
	bookmarksnumbered,
	bookmarksopen=true,
	bookmarksopenlevel=1,
	hypertexnames=false,
	pdfhighlight=/O,
	urlcolor=BrickRed,
	linkcolor=RoyalBlue,
	citecolor=ForestGreen
}

\usepackage{graphicx}
\usepackage{tikz,tikz-cd}
\usetikzlibrary{calc,decorations.markings}

\usepackage[textsize=footnotesize]{todonotes}
\presetkeys{todonotes}{color=Apricot}{}
\usepackage{amsmath,amssymb,amsthm}
\usepackage{mathtools,thmtools} 
\usepackage{bm,braket}
\numberwithin{equation}{section}
\usepackage{nicematrix}

\usepackage[noabbrev]{cleveref}
\AddToHook{cmd/appendix/before}{\crefalias{section}{appendix}}
\crefname{lemma}{lemma}{lemmata}
\Crefname{lemma}{Lemma}{Lemmata}
\crefname{subsection}{subsection}{subsections}
\Crefname{subsection}{Subsection}{Subsections}
\crefname{conjecture}{conjecture}{conjectures}
\Crefname{conjecture}{Conjecture}{Conjectures}
\crefname{properties}{properties}{Properties}
\Crefname{Properties}{Properties}{Properties}
\crefname{introtheorem}{theorem}{theorems}
\Crefname{introtheorem}{Theorem}{Theorems}

\newcommand{\C}{\mathbb{C}}

\theoremstyle{plain}
\newtheorem{theorem}{Theorem}[section]
\newtheorem{proposition}[theorem]{Proposition}

\newtheorem{lemma}[theorem]{Lemma}
\newtheorem{corollary}[theorem]{Corollary}

\theoremstyle{definition}
\newtheorem{definition}[theorem]{Definition}
\newtheorem{remark}[theorem]{Remark}

\newtheorem{example}[theorem]{Example}

\theoremstyle{plain}

\usepackage[
	style=alphabetic,
	sorting=nyt,
	sortcites=true,
	sortcites=ynt,
	maxbibnames=99,
	maxalphanames=4,
	giveninits=true,
	doi=false,
	url=false,
	isbn=false,
	eprint=true,
	backend=bibtex
]{biblatex}
\renewbibmacro{in:}{}
\usepackage{csquotes}
\begin{document}

\title{Bouchard--Eynard topological recursion: x-y duality and integrability}

\author[N. K. Chidambaram]{N. K. Chidambaram}
\address[N. K. Chidambaram]{Departamento de Matemáticas Fundamentales, UNED, Madrid, Spain}
\email{nitin.chidambaram@mat.uned.es}

\author[A. Hock]{A. Hock}
\address[A. Hock]{Section de math\'{e}matiques, Universit\'{e} de Gen\`{e}ve,
Rue du conseil-g\'{e}n\'{e}ral 7-9,
1205 Gen\`{e}ve, Switzerland}
\email{alexander.hock@unige.ch}

\begin{abstract}
	We consider  the Bouchard--Eynard topological recursion, which is an extension of the Eynard--Orantin topological recursion to spectral curves with higher-order ramification points. Such spectral curves are constructed from elementary building blocks of genus zero spectral curves known as the admissible $(r,s)$ spectral curves.  We extend the  $x-y$ duality, recently discovered in the context of the Eynard--Orantin topological recursion, to the Bouchard--Eynard topological recursion. We prove  that the $x-y$ dual to the Bouchard--Eynard topological recursion on the $(r,s)$ spectral curve is, up to a sign, the Bouchard--Eynard topological recursion on the $(r-s,s)$  curve. Consequently, by induction on $r$, we prove that the associated generating function of Bouchard--Eynard topological recursion correlators on the $(r,s)$ spectral curve is an $r$-KdV $\tau$-function. These $\tau$-functions are different from the ones produced by the recently defined generalised topological recursion of Alexandrov, Bychkov, Dunin-Barkowski, Kazarian and Shadrin.
\end{abstract}

\maketitle
\tableofcontents

\section{Introduction}
\label{sec:intro}

In this article, we study the interplay between several recent developments in topological recursion. Topological recursion is a universal procedure that produces, from initial data called a spectral curve, an infinite family of symmetric multi-differentials $\omega_{g,n}$ indexed by $g \geq 0$ and $n \geq 1$. Loosely speaking, a spectral curve consists of a Riemann surface $\Sigma$ equipped with two meromorphic functions $x$ and $y$, together with some additional data. The original topological recursion of Eynard and Orantin \cite{EO07a}  makes two assumptions. First, all zeros of $dx$, the ramification points of $x$, are simple: near each such point $p$ there is a local coordinate $z$ in which $x = x(p) + z^2$. Second, $dy$ is holomorphic and non-vanishing at these ramification points. In this setting, the multi-differentials $\omega_{g,n}$ with $2g-2+n>0$ have poles only at the ramification points of $x$. Depending on the choice of spectral curve, the $\omega_{g,n}$ encode quantities of interest in a range of areas, including enumerative geometry, enumerative combinatorics, and integrable systems.

Over the last few years, several new perspectives on topological recursion have been studied and extended. Here, we want to bring two perspectives together explicitly: first, the so-called $x-y$ duality, and second, Bouchard--Eynard topological recursion, which is an extension of the original one.

\subsection*{$x-y$ duality}
The $x-y$ duality concerns the relation between two infinite families $\omega_{g,n}$ and $\omega_{g,n}^\vee$ which are generated by the same initial data, but with the roles of $x$ and $y$ interchanged. For this to make sense in the setting of Eynard--Orantin topological recursion, we assume that the swapped spectral curve also satisfies the assumptions of Eynard--Orantin topological recursion. In several articles, different aspects of the $x-y$ duality were established \cite{BDKS24,BCGLS21,H24,H23a}, until finally a full proof of the $x-y$ duality in the setting of Eynard--Orantin topological recursion was established in \cite{ABDKS22}. What was proved is the following: if $\omega_{g,n}$ is generated by Eynard--Orantin topological recursion on some spectral curve with $x,y$ as initial data, and $\omega_{g,n}^\vee$ by the same initial data with $x,y$ interchanged, then there is an explicit (combinatorial) formula relating those two infinite families. This formula depends on $x,y$, but its form is universal, in the same sense that Eynard--Orantin topological recursion itself is universal. 

An interesting observation is that the $x-y$ duality formula itself makes sense independently of topological recursion \cite{ABDKS25,BDKS25}. Given a family of symmetric multi-differentials $\{\omega_{g,n}\}_{g,n}$ and a choice of $x,y$, one can apply the universal $x-y$ duality formula to generate another family of multi-differentials, which we will denote by
\[
    \big(\omega_{g,n}\big)^{\vee(x,y)}.
\]
We want to emphasise that the dual family depends not only on the original family of multi-differentials but also on the choice of $x$ and $y$. Moreover, applying the $x-y$ duality formula a second time, with $x$ and $y$ interchanged, gives back the original family.

\subsection*{Bouchard--Eynard topological recursion}
The Bouchard--Eynard topological recursion  \cite{BE13,BHLMR14} is a generalisation of the Eynard--Orantin topological recursion to spectral curves with higher-order ramification points, where $x$ behaves locally as $x=x(p)+z^r$, for $r \geq 2$. The Bouchard--Eynard topological recursion formula can be interpreted as an $r$-holed pair of pants decomposition, while the Eynard--Orantin topological recursion is a usual ($2$-holed) pair of pants decomposition.

Through the formalism of Airy structures \cite{KS18} and the study of representations of $\mathcal W$-algebras, it was found in \cite{BBCCN24} that the Bouchard--Eynard topological recursion is well-defined, i.e., that it produces symmetric multi-differentials $\omega_{g,n}$, if and only if the spectral curve satisfies suitable admissibility conditions.   In this article, we are interested in the spectral curves $C_{r,s}$ on $\mathbb{P}^1$ given by
\[
    x=z^r,\qquad y=z^{s-r},
    \qquad \omega_{0,2}(z_1,z_2)=\frac{dz_1\,dz_2}{(z_1-z_2)^2},
\]
with $r,s \geq 1$, which we will call $(r,s)$ curves. The \emph{admissibility} condition in this setting reads: $s \leq r+1$ and $r\equiv\pm1\pmod{s}$. We also call the $(1,s)$ curves admissible for all $s \geq 1$; in this case $x$ is unramified. We will denote the family of multi-differentials generated by the Bouchard--Eynard topological recursion for an admissible $(r,s)$ curve by $\omega_{g,n}^{(r,s)}$.  Note that for $r>1$ and $1 \leq s < r-1$, the ramification point of $x$ at $z=0$ is also a ramification point of $y$.

Since the $x-y$ duality can be applied to any family of multi-differentials,
a natural question to ask is what the $x-y$ dual to the Bouchard--Eynard correlators on the $(r,s)$ spectral curve is. More precisely, for an admissible $(r,s)$ curve, we ask:
\begin{align}\label{intro:BExydual}
    \big(\omega_{g,n}^{(r,s)}\big)^{\vee(x,y)}
    =\,?
\end{align}
Here, the functions $x=z^r$ and $y=z^{s-r}$ used in the $x-y$ duality formula are precisely those used in the recursive construction of $\omega_{g,n}^{(r,s)}$.

\subsection*{Bouchard--Eynard topological recursion and $x-y$ duality}

Our first main result is that this dual family is again given, up to the sign $(-1)^n$, by Bouchard--Eynard topological recursion with $r$ replaced by $\overline r=r-s$ and $s$ unchanged:

\begin{introtheorem}[part (1) of \cref{thm:KPandxyswap}]\label{thm:intro}
    Let $C_{r,s}$ be an admissible $(r,s)$ curve with $x=z^r$ and $y=z^{s-r}$, where $r>s$ or $r=s-1$, and let $\omega_{g,n}^{(r,s)}$ be the Bouchard--Eynard correlators on this spectral curve. Then, the $x-y$ dual family of multi-differentials $\big(\omega_{g,n}^{(r,s)}\big)^{\vee(x,y)}$ with this $x,y$ agrees, up to the sign $(-1)^n$, with the Bouchard--Eynard correlators on the spectral curve $C_{\overline r,s}$, with  $\overline x =z^{\overline r}$ and $ \overline y =z^{s-\overline r}$, where $\overline r=r-s$, that is,
    \begin{equation}\label{eq:introduality}
        \big(\omega_{g,n}^{(r,s)}\big)^{\vee(x,y)}
        =(-1)^n\,\omega_{g,n}^{(r-s,s)}.
    \end{equation}
\end{introtheorem}

The sign $(-1)^n$ has a simple origin. The dual family is the family of the swapped curve, with the roles of $x$ and $y$ interchanged, whose unstable term is $\omega^\vee_{0,1}=x\,dy=-\overline r\,z^{s-1}dz$. This is the opposite of the unstable term $\overline r\,z^{s-1}dz$ of $C_{\overline r,s}$, and reversing the sign of $\omega_{0,1}$ multiplies the correlators $\omega_{g,n}$ by $(-1)^n$.

This result is a genuinely new example of the $x-y$ duality that falls outside the scope of the existing $x-y$ duality formalism. In all cases where the $x-y$ duality is known, the poles of the multi-differentials on the two sides of the duality are disjoint. In our case, however, for $1 \leq s < r-1$, the multi-differentials on both sides have poles at the point $z=0$.

Let us place this result in the context of a different extension of the Eynard--Orantin topological recursion to spectral curves with higher-order ramification points, known as the \emph{generalised topological recursion} formulated in \cite{ABDKS25}. In generalised topological recursion, one needs to partition the set of so-called special points into two disjoint subsets, called key points and $\vee$-key points. This formulation is directly motivated by the $x-y$ duality, and in fact, satisfies $x-y$ duality almost by definition.  Importantly, generalised topological recursion applies to spectral curves with no admissibility requirement. When both the Bouchard--Eynard topological recursion and the generalised topological recursion are well-defined, they produce different correlators in general.

 In the case of $(r,s)$ spectral curves, generalised topological recursion is defined for all $(r,s)$ with $s \geq 1$. For these curves, the only special point is $z = 0$ and we need to choose which side to assign $z=0$ to. With the natural choice of $z=0$ as a key point, Bouchard--Eynard topological recursion and the generalised topological recursion produce the same correlators if and only if $s = r\pm 1$, i.e., when $y = z^{\pm 1}$ and hence unramified at $z=0$ \cite{ABDKS25}.

  In this context, \Cref{thm:intro} has the following interpretation: the Bouchard--Eynard topological recursion is an algorithm that allows one to split the contribution of a special point ($z=0$ in our case) between the key side and the $\vee$-key side, which falls outside the scope of the generalised topological recursion. Indeed, as mentioned before,  both sides of \eqref{eq:introduality} have poles at $z = 0$ in general.

\subsection*{Consequences: admissibility and $r$-KdV integrability}

Starting from the Bouchard--Eynard correlators $\omega_{g,n}^{(r,s)}$ on a general admissible $(r,s)$ curve with $r \geq 2$, we can reach a trivial family $\omega_{g,n}^{(\pm1,s)} = 0$ (for $2g-2+n>0$), by applying the $x-y$ duality finitely many times with different choices of $x,y$ in each transformation.  In other words, by reversing this sequence of $x-y$ dualities, we are able to reconstruct every family of multi-differentials generated by the Bouchard--Eynard topological recursion for an admissible $(r,s)$ curve starting from a trivial family. This provides an $x-y$ duality perspective on the admissibility condition $r\equiv\pm1\pmod{s}$.

Since the trivial family of correlators is KP integrable with the trivial  KP $\tau$-function $1$, and the universal $x-y$ swap relation preserves KP integrability \cite{ABDKS23b}, we are able to deduce KP integrability  for Bouchard--Eynard topological recursion on any admissible $(r,s)$ curve. To state this theorem, for $2g-2+n>0$ we expand the correlators $\omega_{g,n}^{(r,s)}(z_1,\ldots,z_n)$ at $z_i=\infty$:
\[
	\omega_{g,n}^{(r,s)}(z_1,\ldots,z_n) = (-1)^n \mspace{-30mu} \sum_{\substack{k_1,\ldots,k_n \geq  1 \\ k_1+\cdots+k_n = s(2g-2+n)}} \mspace{-10mu} f^{(r,s)}_{g\,;\,k_1,\ldots,k_n} \prod_{i=1}^n k_i z_i^{-k_i -1} dz_i, 
\]  and collect the expansion coefficients in a generating function
\[
	Z^{r,s}(t_1,t_2,\ldots) := \exp \Bigg(\sum_{\substack{g \geq 0, n \geq 1 \\ 2g-2+n>0}} \frac{\hbar^{2g-2+n}}{n!} \sum_{\substack{k_1,\ldots,k_n \geq  1 \\ k_1+\cdots+k_n = s(2g-2+n)}} f^{(r,s)}_{g; \, k_1,\ldots,k_n} t_{k_1}\cdots t_{k_n} \Bigg).
\]

\begin{introtheorem}[part (2) of \cref{thm:KPandxyswap}]\label{thm:intro2}
    For any admissible $(r,s)$ curve, the generating function $Z^{r,s}$ produced by the Bouchard--Eynard topological recursion is a $\tau$-function of the  $r$-KdV integrable hierarchy.
\end{introtheorem}

Furthermore, in \cref{sec:diff} we provide explicit basis vectors for the associated point on the Sato Grassmannian. These arise from a differential system that extends the Lax form of the quantum curve associated to the Bouchard--Eynard topological recursion on the $(r,s)$ curve that follows from \cite{BE17}.

\subsection*{Proof strategy}

Let us describe the main ideas of the proof. In \cref{sec:diff} we identify the explicit point $\mathbb W_{r,s}$ on the Sato Grassmannian that the Bouchard--Eynard topological recursion on the admissible $(r,s)$ curve should correspond to. We do this by analysing the matrix ODE (quantum curve) associated to  Bouchard--Eynard topological recursion on the $(r,s)$ curve \cite{BE17}, and extending these relations to define explicit basis vectors for $\mathbb W_{r,s}$. Then, by following the techniques of \cite{BCGS26,BEM18}, we prove that any system of correlators $\omega_{g,n}$ on the $(r,s)$ curve that is KP integrable with Sato point $\mathbb W_{r,s}$ and has poles only along $z_i=0$ must coincide with the Bouchard--Eynard correlators $\omega^{(r,s)}_{g,n}$. For this, we  use the uniqueness of solutions to higher loop equations proved in \cite{BBCCN24}.

In \cref{sec:xyswap}, we study the effect of $x-y$ duality on the point $\mathbb  W_{r,s}$ of the Sato Grassmannian. We show that applying $x-y$ duality to the point $\mathbb W_{r-s,s}$, with the choice $x = z^{s-r}$, $y = z^r$, takes us to the point $\mathbb W_{r,s}$. This transformation is realised via a Laplace transform acting on the basis vectors. We rely on the results of \cite{ABDKS23b} regarding the consequences of $x-y$ duality on KP integrability.

In \cref{sec:KP}, we produce a KP integrable system of differentials $\widetilde \omega_{g,n}$ inductively on $r$. The main point is that $x-y$ duality has the effect of shifting $r-s$ to $r$ while keeping $s$ unchanged. Therefore, we can start with the  KP integrable system of differentials with $r=1$ (trivial) or $r = s-1$ (Witten $(s-1)$-spin), and by applying a sequence of $x-y$ dualities (with different choices of $x,y$ in each step) generate a system of KP integrable differentials corresponding to the point $\mathbb  W_{r,s}$. Then, the uniqueness result of \cref{sec:diff} shows that the latter system of KP integrable differentials must correspond to the Bouchard--Eynard topological recursion correlators $\omega_{g,n}^{(r,s)}$.

\begin{remark}
 A possible alternative approach to obtain our results is to construct a family of spectral curves and their corresponding multi-differentials depending on a deformation parameter $t$, from which the results would be obtained in the limit $t\to 0$. In \cite[Prop.~5.8]{ABDKS25}, the multi-differentials related to admissible $(r,s)$ curves were studied by taking limits of explicit formulas obtained from symplectic duality, which can be seen as a generalisation of the $x-y$ duality. The deformation used in \emph{op.~cit.} is different from the families explicitly constructed in \cite{BBCKS25}. Our approach is instead to apply the $x-y$ duality directly to the correlators on the $(r,s)$ curves, without studying the compatibility of the $x-y$ duality with any deformation of spectral curves.
\end{remark}

\subsection*{Further directions}
The integrability results of this article lend further support to the expectation that the generating function $Z^{r,s}$ encodes the descendant integrals of a rank $r-1$ cohomological field theory \cite{BBCCN24,BKS24}. This statement is known for $s=r+1$, where it is the Witten $r$-spin class \cite{DNOPS19} and for $s=r-1$, where it is the $\Theta^r$-class \cite{CGG25,N23a}. For generalised topological recursion on general $(r,s)$ curves, the corresponding CohFT is also known: these are the $\Theta^{(r,s)}$-classes studied in \cite{BCGS26}. All of these are $r$-KdV $\tau$-functions, and can be viewed as analogues of the Witten $r$-spin conjecture \cite{W93,FSZ10}. Forthcoming joint work of Vincent Bouchard and the first-named author \cite{BC27} will provide an interpretation of $Z^{r,s}$ as the descendant potential of an explicit CohFT, thereby settling the CohFT question raised in \cite{BBCCN24,BKS24}.

Another open question is whether the Bouchard--Eynard topological recursion correlators on a general admissible spectral curve are KP integrable. We believe that one can prove this statement using the results of this paper, which correspond to the elementary building blocks, the $(r,s)$ curves, but we do not pursue this direction here.

\subsection*{Acknowledgements}
A.H. was funded by the Swiss National Science Foundation (SNSF) through the
Ambizione project “TRuality: Topological Recursion, Duality and Applications”
under the grant agreement PZ00P2\_\allowbreak223297 and partially by the DFG -- project ID 551478549. N.K.C. is supported by the Ramón y Cajal fellowship RYC2023-042878-I, funded by MCIN/AEI/\allowbreak10.13039/\allowbreak501100011033 and by the European Social Fund Plus (FSE+). We thank Sergey Shadrin, Maxim Kazarian and Vincent Bouchard for helpful conversations. We would also like to thank the organisers of the workshop ``Moduli spaces: theory and coding'' in spring 2023 in Les Diablerets, where one of the authors conjectured the $x-y$ duality statement based on discussions with Sergey Shadrin.

\subsection*{AI disclosure}
We used AI tools for proofreading (in particular, nailing down consistent $(-1)^n$ sign conventions), checking the main results  and language editing. The mathematics is entirely human-generated and written, and the authors take full responsibility for the correctness of the results.

\section{Background}
\label{sec:background}

In this section, we set up the notation and background needed for the paper. We introduce the $(r,s)$ curves, the $x-y$ swap formula and KP integrability.

\subsection{$(r,s)$ curves and  topological recursion}
\label{ssec:rscurves}
The original definition of Eynard and Orantin \cite{EO07a} takes as input a spectral curve, consisting of a Riemann surface $\Sigma$, two meromorphic functions $x$ and $y$ on it, and a symmetric bi-differential whose only pole is a double pole on the diagonal with bi-residue $1$. In this original setting, $x$ has only simple ramification points. The Bouchard--Eynard topological recursion \cite{BE13} allows $x$ to have higher-order ramification points, and the recursion formula changes accordingly.

We now introduce the $(r,s)$ spectral curves, which are the setting of this article.
\begin{definition}\label{def:rs}
For  coprime $r,s \ge 1$, we define $C_{r,s}$ to be the spectral curve defined by the following data:
\[
  \Sigma=\mathbb P^1,\qquad x=z^r,\qquad \omega_{0,1}=r\,z^{s-1}dz, \qquad
  \omega_{0,2} = \frac{dz_1dz_2}{(z_1-z_2)^2}.
\] We will also use the expression $\omega_{0,1} = y dx$, so that $y = z^{s-r}$. The surface $\Sigma$ is the normalisation of the curve defined by $y^{r}-x^{s-r}=0$.
\end{definition}
The $(r,s)$ spectral curves are the building blocks of general spectral curves, since they capture the leading local behaviour of a spectral curve near a ramification point. We exclude $s \leq 0$, since the Bouchard--Eynard topological recursion outputs zero identically.  We will restrict our attention to $(r,s)$ spectral curves throughout this paper.

Now, we introduce the notion of a system of correlators on the $(r,s)$ spectral curve following \cite{BBCKS25}.
\begin{definition}[System of correlators]\label{def:systemmulti}
    We call a collection of meromorphic multi-differentials $\{\omega_{g,n}\}_{g \geq 0,n \geq 1}$ a \emph{system of correlators} on the $(r,s)$ spectral curve $C_{r,s}$ if all the $\omega_{g,n}$ are symmetric, $\omega_{0,1}$ and $\omega_{0,2}$ match the data defining $C_{r,s}$, i.e., $\omega_{0,1} = r z^{s-1} dz$ and $ \omega_{0,2} = \frac{dz_1dz_2}{(z_1-z_2)^2} $, and for $2g-2+n >0$, $\omega_{g,n}$ only has poles along $\bigcup_i \{z_i = 0\}$.
\end{definition}
We will refer to  correlators $\omega_{g,n}$ with $2g-2+n >0$ as \textit{stable correlators}.

 In order for the Bouchard--Eynard topological recursion to produce symmetric correlators, and thus be well-defined, we need the integers $r,s$ to satisfy a certain admissibility condition. This admissibility condition was discovered in \cite{BBCCN24}  by interpreting the Bouchard--Eynard topological recursion as constructing specific vectors in  $\mathcal W$-algebra representations.
\begin{definition}[Admissibility]
    We say that the $(r,s)$ spectral curve $C_{r,s}$, with $r,s\geq 1$, is \emph{admissible} if $r\equiv\pm1\pmod{s}$ and $1 \leq s \leq r+1$. We also call $C_{1,s}$ admissible for all $s \geq 1$.
\end{definition}
For $r=1$, the function $x=z$ is unramified, so the Bouchard--Eynard topological recursion is well-defined on $C_{1,s}$ for all $s \geq 1$ and produces no stable correlators. With this convention, for $s<r$, the curve $C_{r,s}$ is admissible if and only if $C_{r-s,s}$ is admissible.

We do not give the precise definition of the Bouchard--Eynard topological recursion \cite{BE13,BHLMR14} formalism here; see \cite{BBCKS25} for a review. For our purposes, it suffices to know that the Bouchard--Eynard topological recursion is a recursive formula in $(2g-2+n)$ that takes as input an admissible spectral curve   and produces a system of correlators $\{\omega_{g,n}\}_{g,n}$ on it. This extends the usual Eynard--Orantin topological recursion formalism \cite{EO07a} to spectral curves where $x$ has higher-order ramification points.

Let us spell out some of the important properties of the correlators $\omega_{g,n}$ constructed by the Bouchard--Eynard topological recursion on a general spectral curve:
\begin{itemize}
	\item The correlators $\omega_{g,n} $ depend only on $\omega_{0,1}$, $\omega_{0,2}$ and the local deck transformations near the ramification points.
	\item If we rescale $\omega_{0,1} \mapsto \lambda \omega_{0,1}$, the correlators $\omega_{g,n} \mapsto \lambda^{2-2g-n} \omega_{g,n}$.
	\item On admissible spectral curves, the stable correlators $\omega_{g,n}$ have poles only at the ramification points of $x$.
	\item On admissible spectral curves, the $\omega_{g,n}$ are the unique solution of the abstract loop equations that satisfy the projection property (see \cref{ssec:loop_equations} for more details).
\end{itemize}

For an admissible $(r,s)$ spectral curve, we denote the correlators produced by the Bouchard--Eynard topological recursion on $C_{r,s}$ by $\omega_{g,n}^{(r,s)}$, and we use this notation throughout the paper. On $C_{r,s}$, the ramification points of $x$ are $z=0$ and $z=\infty$. However, the ramification point at $z= \infty$ does not contribute in the Bouchard--Eynard topological recursion formula. Thus, the only ramification point of interest is at $z=0$ and the stable correlators $\omega_{g,n}^{(r,s)}$ have poles only at $z_i = 0$.  Moreover, under a simultaneous rescaling $z_i \mapsto \lambda z_i$, the $\omega_{g,n}^{(r,s)}$ are homogeneous of degree $s(2-2g-n)$.

\begin{remark}[The curve $C_{-1,s}$]\label{rem:Cminus1}
The data of \cref{def:rs} also make sense for $r=-1$, and give the curve $C_{-1,s}$ with
\[
  x=z^{-1},\qquad y=z^{s+1},\qquad \omega_{0,1}=-z^{s-1}dz,\qquad \omega_{0,2} = \frac{dz_1dz_2}{(z_1-z_2)^2}.
\]
This curve is not admissible in the sense above, since the condition $s\le r+1$ fails. However, $x$ is a coordinate on $\mathbb P^1$, so it has no ramification points. The Bouchard--Eynard topological recursion formula is a sum over the ramification points of $x$, so on $C_{-1,s}$ it is well-defined and produces no stable correlators, and we write $\omega^{(-1,s)}_{g,n}=0$ for $2g-2+n>0$. This curve appears only at the end of the chain of $x-y$ swaps for $r\equiv-1\pmod s$ (see \cref{ssec:swapcurve} and \cref{cor:chain}).
\end{remark}

\begin{remark}[Comparison with generalised topological recursion]
An alternative extension of the Eynard--Orantin topological recursion to spectral curves with higher-order ramification points was introduced recently in \cite{ABDKS25} and named \textit{generalised topological recursion}, and it is worth comparing the two formalisms on $(r,s)$ spectral curves. In contrast with the Bouchard--Eynard topological recursion, generalised topological recursion is well-defined on all $(r,s)$ spectral curves without any  admissibility requirements. For admissible curves, where both are well-defined, the formalisms produce different results unless $s=r-1$ or $s=r+1$.
\end{remark}

\subsection{The $x-y$ swap formula}
\label{ssec:swapformula}

A duality transformation in topological recursion, called $x-y$ duality, has been formulated and studied intensively in the last few years. We also call it the $x-y$ swap, and use the two terms interchangeably. Let us assume that we are in the  setting of the Eynard--Orantin topological recursion, where all the zeros of $dx$ are simple and $dy$ is holomorphic and non-vanishing at those zeros. Furthermore, assume that $dy$ also has only simple zeros and $dx$ is holomorphic and non-vanishing at those zeros. Then, one can apply Eynard--Orantin topological recursion to the spectral curve $(\Sigma,y,x,\omega_{0,2})$, where $x$ and $y$ are swapped, so that $\omega^\vee_{0,1}=x\,dy$. This provides a second
system of correlators; let us denote it by
$\{\omega_{g,n}^{\vee}\}_{g,n}$. In \cite{ABDKS22}, an
explicit formula relating these two systems was proved. One can
essentially write:
\begin{align}\label{dualxyexpression}
    \omega^{\vee}_{g,n}
    = \text{Expr}_{g,n}\bigg(
    \big\{\omega_{h,m}\big\}_{2h+m-2 \leq 2g+n-2},
    \{dx_i,dy_i\}_{i=1,\dots,n},
    \bigg\{\frac{dx_i\,dx_j}{(x_i-x_j)^2}\bigg\}_{i\neq j}
    \bigg),
\end{align}
where $x_i=x(z_i)$ and $y_i=y(z_i)$.
For fixed $g,n$, this is an algebraic expression consisting of finitely
many terms involving derivatives of $\omega_{h,m}$, $dx$,
and $dy$. It is a duality in the following sense: if we apply the same
formula with $x$ and $y$ swapped to the system
$\{\omega_{g,n}^{\vee}\}_{g,n}$, we get the original system
back, that is,
\begin{align}\label{dualxyexpressiondual}
    \omega_{g,n}
    = \text{Expr}_{g,n}\bigg(
    \big\{\omega_{h,m}^{\vee}\big\}_{2h+m-2 \leq 2g+n-2},
    \{dy_i,dx_i\}_{i=1,\dots,n},
    \bigg\{\frac{dy_i\,dy_j}{(y_i-y_j)^2}\bigg\}_{i\neq j}
    \bigg).
\end{align}

The explicit formula in \eqref{dualxyexpression} has already led to
several generalisations and extensions studied in different contexts.
Let us emphasise that in \eqref{dualxyexpression}, the system of
correlators $\{\omega_{g,n}\}_{g,n}$ is generated
by Eynard--Orantin topological recursion for a specific choice of $x,y$, and
$\{\omega_{g,n}^{\vee}\}_{g,n}$ for the same choice with $x,y$
swapped. Exactly these $x,y$ are used in the $x-y$ duality expression
\eqref{dualxyexpression}.

It was shown later \cite{BDKS25,ABDKS25} that this duality applies in a
much more general setting, independently of topological recursion. Let us
explain this now. Take \emph{any} collection of symmetric multi-differentials $\{\omega_{g,n}\}_{g,n}$, leaving out $\omega_{0,1}$, whose members with $2g-2+n>0$ are regular on the diagonals. It does not have to be related to
topological recursion at all. Then the right-hand side of
\eqref{dualxyexpression} makes sense with $dx,dy$ as additional inputs,
provided neither is identically zero. Thus, by \eqref{dualxyexpression},
we \emph{define} the $x-y$ dual system
$\{\omega_{g,n}^{\vee(x,y)}\}_{g,n}$ by
\begin{align}\label{dualxyexpressionuniversal}
    \omega^{\vee(x,y)}_{g,n}
    \coloneqq \text{Expr}_{g,n}\bigg(
    \big\{\omega_{h,m}\big\}_{2h+m-2 \leq 2g+n-2},
    \{dx_i,dy_i\}_{i=1,\dots,n},
    \bigg\{\frac{dx_i\,dx_j}{(x_i-x_j)^2}\bigg\}_{i\neq j}
    \bigg).
\end{align}
We fix the normalisation of this formula once and for all. The formula of \cite[eq.~(1.13)]{ABDKS22} is written with the convention $\omega_{0,1}=-y\,dx$ and  $\omega^\vee_{0,1}=-x\,dy$. Throughout this paper $\omega_{0,1}=y\,dx$, so $\text{Expr}_{g,n}$ in \eqref{dualxyexpressionuniversal} denotes the formula of \cite{ABDKS22} with $y$ replaced by $-y$. With this normalisation, $\omega^{\vee(x,y)}$ is a system for the pair $(y,x)$: its unstable term is $\omega^\vee_{0,1}=x\,dy$, and in the setting of Eynard--Orantin topological recursion it sends the correlators of $(\Sigma,x,y,\omega_{0,2})$ to those of $(\Sigma,y,x,\omega_{0,2})$, as in \eqref{dualxyexpression}. 

In other words, for a given system of correlators and a choice of
$dx,dy$, there exists a unique dual family of correlators
$\{\omega_{g,n}^{\vee(x,y)}\}_{g,n}$. We will call this the universal
$x-y$ duality because it satisfies the following duality formula
\cite{ABDKS24a,ABDKS25} for any such family and any such choice of
$dx,dy$:
\begin{align}\label{universalxydualityformula}
    \{\omega_{g,n}\}_{g,n}
    =\big(\{\omega_{g,n}^{\vee(x,y)}\}_{g,n}\big)^{\vee(y,x)}.
\end{align}

\begin{remark}
    For a given system of multi-differentials $\{\omega_{g,n}\}_{g,n}$,
    the universal $x-y$ duality formula \eqref{dualxyexpressionuniversal}
    is in general quite involved and consists of a sum over weighted
    bipartite graphs decorated by the $\omega_{h,m}$. However, if
    $\omega_{g,n}=\delta_{g,0}\delta_{n,2}\,\omega_{0,2}$, then the expression in
    \eqref{dualxyexpressionuniversal} simplifies considerably, while still
    giving a generally non-trivial $x-y$ dual system
    $\{\omega_{g,n}^{\vee(x,y)}\}_{g,n}$ by an explicit determinantal
    formula. For instance, if $\omega_{g,n}=\delta_{g,0}\delta_{n,2}\,\omega_{0,2}$
    and we choose $x=z$ and $y=z^2$, the $x-y$ dual family consists
    of the Kontsevich--Witten multi-differentials,
    given by an explicit formula, whereas the Eynard--Orantin topological recursion computes them recursively
    in $2g-2+n$. Explicit formulas for the corresponding $n$-point
    functions are known from Buryak \cite{MR3634517} and Okounkov
    \cite{MR1902297}. Their equivalence was proved in \cite{MR4320810}.
    The relation to the formula obtained from $x-y$ duality in this
    simplest non-trivial example is given by a Laplace transform
    \cite{ABDKS22,Hock:2023qii}.
\end{remark}

\subsection{ KP integrability and $x-y$ swap}

The KP integrable hierarchy is an integrable system of PDEs for  a so-called $\tau$-function.  We explain the Sato Grassmannian point of view on KP integrability \cite{MJD00b}, since this is the point of view we adopt in this paper. Throughout, $\hbar$ is a formal parameter, and we work over the field $\mathbb C (\!(\hbar )\!)$. Following \cite{SegalWilson85}, a point in the big cell of the Sato Grassmannian is a $\mathbb C(\!(\hbar)\!)$-linear subspace of $\mathbb C(\!(\hbar)\!)(\!(z^{-1})\!)$ admitting a basis $\{\phi_i\}_{i\ge 1}$ with \[
    \phi_i = z^{i-1}(1+O(z^{-1})).
\] Equivalently, the projection onto the polynomial part $\mathbb C(\!(\hbar)\!)[z]$ (with complement $z^{-1}\mathbb C(\!(\hbar)\!)[\![z^{-1}]\!]$) restricts to an isomorphism on the subspace. In this paper, we will always work in the big cell. Under the boson--fermion correspondence, a point of the Sato Grassmannian corresponds to a KP $\tau$-function. Under this correspondence, the Pl\"ucker relations cutting out the Sato Grassmannian in the projectivised fermionic Fock space are equivalent to the Hirota bilinear equations of the KP hierarchy satisfied by the $\tau$-function.

We describe the notion of KP integrability for a collection of multi-differentials on a genus zero curve following \cite{ABDKS23b}.  Let $ \omega = \{\omega_{g,n}\}_{g,n}$ be a collection of symmetric  meromorphic differentials on $\mathbb P^1_z$, with $\omega_{0,2}=\tfrac{dz_1 dz_2}{(z_1-z_2)^2}$.  A point $o$ is called \emph{regular} if every $\omega_{g,n}$ with $(g,n)\ne(0,1)$ is regular at $(o,\dots,o)$, after subtracting $dw_1dw_2/(w_1-w_2)^2$ from $\omega_{0,2}$ in a local coordinate $w$.  At this point, we can expand the $\omega_{g,n}$ for $2g-2+n \geq 0$ as 
\[
	\omega_{g,n}(w_{[n]}) - \delta_{g,0} \delta_{n,2} \frac{dw_1dw_2}{(w_1-w_2)^2} = \sum_{k_1,\ldots,k_n = 1}^\infty f_{g; \, k_1,\ldots,k_n} \prod_{i=1}^n k_i w_i^{k_i-1} d w_i.
\]
Such an expansion gives a formal series $Z_{o,w}[\omega]$ by the following formula:
\[
	Z_{o,w}[\omega] := \exp \Bigg(\sum'_{g \geq 0, n \geq 1} \frac{\hbar^{2g-2+n}}{n!} \sum_{k_1,\ldots,k_n = 1}^\infty f_{g; \, k_1,\ldots,k_n} t_{k_1}\cdots t_{k_n} \Bigg),
\] where the $'$ in the sum indicates that we omit $(g,n) = (0,1)$.

 The collection of differentials $\omega$ is said to be \emph{KP integrable} if $Z_{o,w}[\omega]$ is a KP $\tau$-function.  In fact, this statement does not depend on the base point $o$ or the choice of local coordinate $w$ \cite[Theorem 2.3]{ABDKS23b}, and hence KP integrability can be phrased as a property of the collection of differentials themselves. Moreover, since 
 $\omega_{0,1}$ does not appear in the definition of $Z_{o,w}[\omega]$, KP integrability does not depend on $\omega_{0,1}$.  In this paper, we will always use $o = \{z = \infty\}$ as the point of expansion, and use the local coordinate $w = 1/z$. Consequently, we always have $\omega_{0,2} -dw_1dw_2/(w_1-w_2)^2 = 0 $. 

Let us introduce the generating function $Z^{r,s}$ of the Bouchard--Eynard topological recursion correlators $\omega_{g,n}^{(r,s)}$ on the $(r,s)$ spectral curve $C_{r,s}$.

\begin{definition} Let $C_{r,s}$ be an admissible spectral curve. We define the generating function  $Z^{r,s}$ of the Bouchard--Eynard topological recursion correlators $\omega_{g,n}^{(r,s)}$ on $C_{r,s}$ as
\[
	Z^{r,s}(t_1,t_2,\ldots) := Z_{o,w}[\omega^{(r,s)}](t_1,t_2,\ldots),
\] where $o = \{z = \infty\}$ and the local coordinate $w = 1/z$.
\end{definition}
Since the stable correlators $\omega_{g,n}^{(r,s)}$ are homogeneous of degree $s(2-2g-n)$ with poles only at $z_i = 0$, the expansion coefficients $f^{(r,s)}_{g;k_1,\ldots,k_n}$  are zero unless  $k_1+\cdots+k_n = s(2g-2+n)$.

\subsubsection{$x-y$ swap}
 One can apply the $x-y$ swap formula to any collection of differentials for some choice of meromorphic functions $x$ and $y$ on $\mathbb P^1$. Then, one of the main theorems of \cite{ABDKS23b} is that KP integrability is preserved under $x-y$ swap. 
\begin{theorem}[{\cite{ABDKS23b}}]\label{thm:ABDKSKP}
Let $\omega$ be a collection of symmetric meromorphic differentials on $\mathbb P^1_w$ with $\omega_{0,2} = \frac{dw_1 dw_2}{(w_1-w_2)^2}$. For a pair $(x,y)$ of meromorphic functions,  let $\omega^{\vee (x,y)}$ be the collection produced by $x-y$ swap.   Then $\omega$ is KP integrable if and only if $\omega^{\vee  (x,y)}$ is KP integrable.  
\end{theorem} 

Moreover, under certain conditions, the authors of \cite{ABDKS23b} provide an explicit formula for basis vectors of the Sato point of $\omega$ in terms of basis vectors of the Sato point of the dual $\tau$-function of the swapped differentials $\omega^{\vee  (x,y)}$. 
\begin{theorem}[{\cite[Corollary 3.17]{ABDKS23b}}]\label{thm:ABDKSKP_explicit}
Let $\omega$ be a collection of symmetric meromorphic differentials on $\mathbb P^1_w$ with $\omega_{0,2} = \frac{dw_1 dw_2}{(w_1-w_2)^2}$, and let $\omega^{\vee (x,y)}$ be its $x-y$ swap for a pair of meromorphic functions $(x,y)$.  Let $o$ be a regular point of $\omega^{\vee (x,y)}$, let $z$ be a function near $o$ with a simple pole at $o$,\footnote{In the language of \cite[Corollary 3.17]{ABDKS23b}, we are choosing the local coordinate at $o$ to be $1/z$.} and assume that $dx\,dy$ has a pole of order $\ge3$ at $o$.\footnote{This condition means that $o$ is not a special point in the sense of \cite{ABDKS23b}, and hence $o$ is a regular point for $\omega$ as well.}  Assume that $\omega^{\vee (x,y)}$ is KP integrable, and let $\mu_i = \zeta^{i-1}(1+O(\zeta^{-1}))$, $i\ge1$, be a basis of the Sato point for $Z_{o,w}[\omega^{\vee (x,y)}]|_{\hbar \mapsto -\hbar}$. Then the Sato point for  $Z_{o,w}[\omega]$ is spanned by the vectors
\[
  T[\mu_i](z)=\sqrt{\frac{x'(z)}{2\pi\hbar}} \int \mu_i(\zeta)\sqrt{y'(\zeta)}\,
  e^{-\frac1\hbar \big(x(z)(y(z)-y(\zeta)) + \int_z^\zeta x\,dy\big)}\,d\zeta.
\]
\end{theorem}
This is \cite[Corollary 3.17]{ABDKS23b} written in the normalisation of \cref{ssec:swapformula}; in the normalisation of \cite{ABDKS23b}, $\omega$ is a system for the pair $(x,-y)$. The substitution $\hbar\mapsto-\hbar$ is not a choice of sign convention. Since $\omega_{g,n}$ comes with the factor $\hbar^{2g-2+n}$ in $Z_{o,w}[\omega]$, we have $Z_{o,w}[\omega^{\vee (x,y)}]|_{\hbar\mapsto-\hbar}=Z_{o,w}[(-1)^n\omega^{\vee (x,y)}]$, which is the dual $\tau$-function of \cite[Section 3.6]{ABDKS23b}.

The  integrals are formal Gaussian integrals at the critical point $z=\zeta$ (see \cref{sec:xyswap} for more details).  By expanding around a critical point, we can see that  $T[\mu_i](z) = z^{i-1}(1+O(z^{-1}))$, and hence they indeed define a point on the big cell.   If $\omega^{\vee (x,y)}$ is trivial (i.e., the associated $\tau$-function $Z_{o,w}[\omega^{\vee (x,y)}] = 1$), we can choose $\mu_i(\zeta) = \zeta^{i-1}$.

\section{Differential systems and loop equations}
\label{sec:diff}
In this section, we study the differential systems arising from Bouchard--Eynard topological recursion on the $(r,s)$ spectral curves. We use these systems to define wave functions $\psi_k$, which determine a point $\mathbb W_{r,s}$ on the Sato Grassmannian. Then, we prove that a system of correlators on the $(r,s)$ spectral curve that is KP integrable with Sato point $\mathbb W_{r,s}$ satisfies the higher abstract loop equations \cite{BBCCN24,BBCKS25}. Consequently, any such system of correlators must coincide with the Bouchard--Eynard topological recursion correlators. 

\subsection{Quantum curve} 
\label{ssec:quantum_curve}
We start with the quantum curve of the $(r,s)$ spectral curve $C_{r,s}$ as derived in \cite{BE17} (see also \cite{BBKN25}). We choose the base point of integration $o$ to be $z = \infty $, and define the \emph{wave function}
\begin{equation}\label{eq:wavefunction}
  \psi^{(r,s)}(z):=\exp\Big(\frac{1}{\hbar} S_0(z)+S_1(z)+\sum_{2g-2+n>0}\frac{\hbar^{2g-2+n}}{n!}
  \int_o^z\!\!\cdots\!\int_o^z\omega_{g,n}^{(r,s)}\Big).
\end{equation}
Here the order $\hbar^{0}$ term $S_1(z) :=-\tfrac12\log\frac{dx}{dz}$ is the regularised value of $\frac12\int_o^z\!\int_o^z\big(\omega_{0,2} -\frac{dx_1dx_2}{(x_1-x_2)^2}\big)$, and the order $\hbar^{-1}$ term $S_0(z) := \frac{r z^s}{ s}$ is the regularised value of $ \int_o^z \omega_{0,1}$. Since the stable correlators  are residue-free and regular at $z=\infty$, the iterated integrals are well-defined.

For a large class of compact genus zero spectral curves, Bouchard and Eynard proved in \cite{BE17} that the wave function defined as above is annihilated by an explicit quantisation of the spectral curve.  In order to state the result for $(r,s)$ spectral curves, define
\[
	\epsilon_i := \left \lfloor \frac{ (r-s) i}{r} \right \rfloor -  \left \lfloor \frac{(r-s)(i-1)}{r} \right \rfloor, \qquad 1 \leq i \leq r
\]  Note that $\epsilon_i \in \{0,1\}$ if $1 \leq s \leq r-1$. With the differential operators $\hat{x} = x$ and $\hat{y} = \hbar \frac{d}{dx}$, we define the following operators
\begin{equation}\label{eq:defP}
	\mathsf P_{r,s}(\hat{x},\hat{y}) := (\hat{x})^{\epsilon_1} \hat{y}  (\hat{x})^{\epsilon_2} \hat{y} \cdots (\hat{x})^{\epsilon_r} \hat{y} .
\end{equation} For $1 \leq s \leq r-1$, the commutative symbol of $\mathsf P_{r,s}$ is $x^{r-s} y^r$ since $\sum_i \epsilon_i = r-s$. 
\begin{proposition}[{\cite[Lemma 5.14]{BE17}}]
\label{prop:qc}
For any admissible $(r,s)$, we have the following quantum curve:
\[
	\big( \mathsf P_{r,s}(\hat{x},\hat{y}) - 1 \big) \psi^{(r,s)} = 0.
\]
\end{proposition}
\begin{proof}
	For $r \geq 2$, this is precisely the statement of \cite[Lemma 5.14]{BE17} applied to the $(r,s)$ spectral curve. The constants $C_k$ all vanish since they are limits as $z \to \infty $ of negative powers of $z$. This operator is also written out explicitly in \cite[Theorem 4.17]{BBKN25}. For $r=1$, the stable correlators $\omega_{g,n}^{(1,s)} = 0$ and $\mathsf P_{1,s} = \hat{x}^{1-s} \hat{y}$, and  the quantum curve equation $ \hat{y} \, \psi^{(1,s)} = \hat{x}^{s-1}  \psi^{(1,s)}$ holds trivially. 
\end{proof}
\begin{example}
	For $s=r+1$, this is the $r$-Airy  differential equation $(\hat{y}^r-\hat{x}) \psi^{(r,r+1)} = 0 $. For $s=1$, we get $\Big(\hat{y} \big( \hat{x} \hat{y} \big)^{r-1} - 1\Big) \psi^{(r,1)} = 0$, which reduces to the Bessel differential equation of order $0$ for $r=2$. 
\end{example}

Our next goal is to express this quantum curve as the following equivalent $r \times r$ first-order matrix differential equation
\[
	\hbar \partial_x \Psi = \mathcal D \Psi,
\] with $\mathcal D$ defined as the matrix
\begin{equation}\label{eq:defD}
  \mathcal D=\begin{pmatrix}0&x^{-1}I_{r-s}\\ I_s&0\end{pmatrix}\quad \text{for} \, \, s<r,\qquad
  \mathcal D=\begin{pmatrix}0&I_{r-1}\\ x&0\end{pmatrix}\quad \text{for} \, \, s=r+1,\qquad
  \mathcal D=x^{s-1}\quad \text{for} \, \, r=1.
\end{equation} Here $I_{k}$ is the $k \times k$ identity matrix. Note that the vanishing of the characteristic polynomial of the matrix $\mathcal D$  precisely gives the defining equation of the spectral curve:  $\det(y-\mathcal D) =0 $ gives the vanishing $ y^{r} - x^{s-r} = 0$. We will express the solution vector $\Psi$  in terms of the wave function $\psi^{(r,s)}$ and its derivatives. 

We begin by introducing the following notation. For any admissible $(r,s)$ with $s<r$ and $0 \leq i \leq r$, we define
\[
	\alpha(i) := 1 + \langle (r-s)i \rangle_r,
\] where $\langle k \rangle_r$ is the unique element in $\set{0,\ldots,r-1}$ that is congruent to $k$ modulo $r$. The point of this definition is that the assignment $i \mapsto \alpha(i)$ is a bijection $\set{1,\ldots,r} \to \set{1,\ldots,r}$, and we will define the components of the solution vector using this bijection. Note that $\alpha(r) = 1$ and by convention, we define $\alpha(0) := 1$. One useful property is the relation
	\begin{equation} \label{eq:alpharel}
		\alpha(i-1) = \alpha(i) + r (\epsilon_i-1) + s.
	\end{equation}

With this setup, we are ready to  define the components of the solution vector $\Psi$.
\begin{definition}
	For any admissible $(r,s)$, set $\psi_{1} := \psi^{(r,s)}$. Then, for $s<r$, define the \emph{wave functions} $\psi_2,\ldots,\psi_r$ by the following equations:
	\begin{equation}\label{eq:psidef}
		 \psi_{\alpha(i-1)} := (\hat{x})^{\epsilon_i} \hat{y} \, \psi_{\alpha(i)} \qquad  \text{ for } i = r,\ldots,2.
	\end{equation} 
	For $s=r+1$, set $\psi_i:=\hat{y}^{i-1}\psi^{(r,r+1)}$ for all $1\le i\le r$. 
\end{definition}
In the case $s<r$, \cref{eq:psidef} defines $\psi_1,\ldots,\psi_r$ since $\alpha$ is a bijection on the set $\set{1,\ldots,r}$. Each step of this recursion applies $\hat{y}$ and then multiplies by $x$ if $\epsilon_i = 1$, following the definition \eqref{eq:defP} of $\mathsf P_{r,s}$. 

In fact,  \cref{eq:psidef} holds for $i=1$ as well: it reads $\psi_1 = \hat{y} \psi_{r-s+1} $ (since $\epsilon_1 = 0$ and $\alpha(1) = r-s +1$).  Composing all the relations of \eqref{eq:psidef} for $i=r,\ldots,2$ together and applying $\hat{y}$ on the left gives  $\hat{y} \psi_{r-s+1} = \mathsf P_{r,s}(\hat{x},\hat{y}) \psi_1 $. But the right-hand side $\mathsf P_{r,s}(\hat{x},\hat{y}) \psi_1 = \psi_1$, by the quantum curve of \cref{prop:qc}, which proves the $i=1$ equation.

\begin{lemma} \label{lem:matrixODE}
The vector 
\[
	\Psi := (\psi_1,\ldots,\psi_r)^T
\] satisfies the matrix differential equation 
\[
	\hbar \partial_x \Psi = \mathcal D \Psi,
\] with $\mathcal D$ as defined in \eqref{eq:defD}. Conversely, the first component of $\Psi$ satisfying this matrix ODE is a solution to the quantum curve, i.e. $\mathsf P_{r,s}(\hat x,\hat y)\psi_1 = \psi_1$.
\end{lemma}
\begin{proof}
Let $s < r$. For $1 \leq k \leq r$, let $i \in \set{1,\ldots,r}$ be the index with $k = \alpha(i)$. The definition of the $\psi_k $ in \eqref{eq:psidef}, along with \cref{eq:alpharel}, gives
\[
	\hbar \partial_x \psi_k = x^{-\epsilon_i} \psi_{k+r(\epsilon_i-1)+s}. 
\] From \cref{eq:alpharel}, we see that $\epsilon_i = 1$ if and only if $k \leq r-s$. Therefore,  we get the differential system 
\begin{equation} \label{eq:matrixODEincomponents}
	\hbar \partial_x \psi_k = x^{-1} \psi_{k+s} \quad \text{for} \quad  1\leq k \leq r-s, \qquad \hbar \partial_x \psi_k =  \psi_{k-r+s} \quad \text{for} \quad r-s <  k \leq r,
\end{equation} which is the matrix differential equation expressed in components. The cases of $r=1$ and $s=r+1$ are analogous (simpler) calculations. The converse statement follows since composing all the relations \eqref{eq:matrixODEincomponents} gives the quantum curve.
\end{proof}

\begin{example}
For $(r,s) = (3,1)$, the matrix ODE is explicitly given  as
\[
	\hbar \partial_x 
	\begin{pmatrix}
	\psi_1\\
	\psi_2  \\
	 \psi_3
	 \end{pmatrix}
	=
	\begin{pmatrix}
	0& x^{-1} & 0 \\
	0 & 0 & x^{-1} \\
	 1&0 & 0
	 \end{pmatrix}
	 \begin{pmatrix}
	\psi_1\\
	\psi_2  \\
	 \psi_3
	 \end{pmatrix}.
\]  

\end{example}

\begin{remark}[Comparison with generalised topological recursion]
\label{rem:BCGScomparison}
Let us compare the matrix ODE that we obtain here for the Bouchard--Eynard topological recursion with the one obtained in \cite{BCGS26} for generalised topological recursion. For $s < r$, the matrix $\mathcal D^{\mathrm{gTR}}$ of  \cite{BCGS26} 
\[
  \mathcal D^{\mathrm{gTR}} = \mathcal D + \frac{\hbar}{2(r-s)x}\,
  \operatorname{diag}\bigl(1-(r-s),\, 3-(r-s),\, \dots,\, (r-s)-1,\,
  \underbrace{0,\dots,0}_{s}\bigr),
\] 
differs from our matrix $\mathcal D$ only by the additional $\hbar$ terms along the diagonal.
\end{remark}

\subsection{The point $\mathbb W_{r,s}$ on the Sato Grassmannian}
In this section, we extend the definition of the wave functions $\psi_1,\ldots,\psi_r$ to define  $\psi_k$ for all $k \in \mathbb Z$. These wave functions will be used to define a point on the Sato Grassmannian, which we will identify in \cref{sec:KP} as the point corresponding to the Bouchard--Eynard topological recursion on the $(r,s)$ curve. 

For $s<r$, recall that the wave functions $\psi_1,\ldots,\psi_r$ satisfy the following equations:
\begin{equation}\label{eq:diffsystem}
	 \hbar \partial_x \psi_k =  \psi_{k-(r-s)} \quad \text{for} \quad r-s <  k \leq r, \qquad x \hbar \partial_x \psi_k =  \psi_{k+s} \quad \text{for} \quad  1\leq k \leq r-s.
\end{equation}
We define  $\psi_k$ for any $k \in \mathbb Z$ by extending these relations.
\begin{definition}\label{def:psi_allk}
Let $s<r$. Define the \emph{wave functions} $\psi_k$ for any $k \in \mathbb Z$ to be the unique collection extending $\psi_1,\ldots,\psi_r$ by  the following relations
\begin{equation}\label{eq:psidef_allk}
	\hbar \partial_x \psi_k = \psi_{k-(r-s)},\qquad \qquad x \psi_k = \psi_{k+r} + \hbar \bigg \lceil \frac{k}{r-s} \bigg \rceil \psi_{k+r-s}.
\end{equation}
\end{definition} 
Indeed, this set of equations  defines the  $\psi_k $ uniquely: the first equation defines $\psi_k := \hbar \partial_x \psi_{k+r-s}$ for all $k \leq 0$, while the second equation defines $\psi_k := x \psi_{k-r}- \hbar \lceil (k-r)/(r-s) \rceil \psi_{k-s}$ for all $k >r$.  With these definitions,  we can easily check that all the relations of \cref{eq:psidef_allk} are satisfied. 

Before justifying the definition of the $\psi_k$, let us analyse the behaviour  of the $\psi_k$ in $z$. This behaviour is essential for extracting basis vectors for a point on the Sato Grassmannian from the $\psi_k$.
\begin{lemma}\label{lem:formofpsi}
	For admissible $(r,s)$ with $s<r$, and any $k \in \mathbb Z$,
	\[
		\psi_k \in \frac{\exp( \hbar^{-1} S_0(z)) }{\sqrt{r z^{r-1}}} z^{k-1} ( 1 + \hbar z^{-s} \mathbb C[\![ \hbar z^{-s} ]\!] ).
	\]
\end{lemma}
\begin{proof}
	Let us start by proving the statement for $k=1$, i.e., for the wave function $ \psi_1 = \psi^{(r,s)}$. As explained in \cref{ssec:rscurves}, the stable correlators $\omega_{g,n}^{(r,s)}$  have poles only at $z_i = 0$, and are  homogeneous differentials of degree $s(2-2g-n)$. Hence, after the integration and specialisation procedure of \eqref{eq:wavefunction}, we always get $\hbar$ and $z$ appearing in the combination $\hbar^{2g-2+n} z^{-s(2g-2+n)}$ from the stable correlators. This proves the statement for $k=1$.

	For $k \neq 1$ and $s<r$, all the $\psi_k$ are expressed in terms of $x$ and $\hbar \partial_x$ applied to the wave function $\psi^{(r,s)}$. Therefore, it is enough to check that the statement of the lemma is consistent with \cref{eq:psidef_allk} defining the $\psi_k$ in general. Applying $\hbar \partial_x $ to a series  in $\frac{\exp( \hbar^{-1} S_0(z))}{\sqrt{r z^{r-1}}} z^{k-1} ( 1 + \hbar z^{-s} \mathbb C[\![ \hbar z^{-s} ]\!] )$ shifts the exponent $k-1$ to  $k-1-(r-s)$, while multiplication by $x$ shifts it to $k-1+r$. 
\end{proof}

\begin{remark}
	 \Cref{def:psi_allk} naturally arises if one looks for relations that generalise the equations \eqref{eq:diffsystem} while looking for elements that have the form given in \cref{lem:formofpsi}. In fact, if one imposes the first relation $\hbar \partial_x \psi_k = \psi_{k-r+s}$, and requires the behaviour of \cref{lem:formofpsi}, the second relation follows naturally. Indeed, we would then need to have 
	 \[
	 	 x\psi_k=\psi_{k+r}+\sum_{j\ge1}a_{k,j}\,\hbar^j\,\psi_{k+r-sj},\qquad a_{k,j}\in \mathbb C .
	 \] If we apply $[\hbar\partial_x,x]=\hbar$ to $\psi_k$, and use  $\hbar \partial_x \psi_k = \psi_{k-(r-s)}$, we get 
	\[
  		\sum_{j\ge1}\big(a_{k,j}-a_{k-(r-s),j}\big)\hbar^j\,\psi_{k+s-sj}=\hbar\,\psi_k .
	\]
	Hence $a_{k,1}-a_{k-(r-s),1}=1$, and $a_{k,j} = a_{k-(r-s),j}$ for $j\ge2$. Therefore,  it suffices to compute them for $1-(r-s)\le k\le0$. In this range, we have $x \psi_k = \psi_{k+r}$ by \cref{eq:diffsystem}, which gives $a_{k,j} = 0$ for all $j \geq 1$. Outside this range, the vanishing still holds for $a_{k,j}$ with $j\geq 2$, and the relation $a_{k,1}-a_{k-(r-s),1}=1$ fixes $a_{k,1}$ to be $\big \lceil k/(r-s) \big\rceil$.
\end{remark}

\begin{remark}[The case $s= r+1$] In the case $s= r+1$ with $r \geq 2$, we  define $\psi_k$ for any $k \in \mathbb Z$ directly as  $\psi_k:=\hat{y}^{k-1}\psi^{(r,r+1)}$. Here  $(\hat{y})^{-1}$ is interpreted as an antiderivative $\hbar^{-1} \! \int \bullet \,  dx$ where the constant of integration is fixed such that $\psi_k \in \frac{\exp( \hbar^{-1} S_0(z)) }{\sqrt{r z^{r-1}}} z^{k-1} ( 1 + \hbar z^{-s} \mathbb C[\![ \hbar z^{-s} ]\!] )$. The statement of \cref{lem:formofpsi} still holds in this case, and so does the first relation of \eqref{eq:psidef_allk}, which reads $\hbar\partial_x\psi_k=\psi_{k+1}$. The second relation is replaced by
\begin{equation}\label{eq:xpsi_Airy}
	x\psi_k=\psi_{k+r}-(k-1)\,\hbar\,\psi_{k-1}.
\end{equation}
For $k\geq1$, this follows from the $r$-Airy equation $\hat{y}^r\psi_1=x\psi_1$ and the commutation relation $[\hat{y},x]=\hbar$. For $k\leq0$, it follows by downward induction on $k$: applying $\hat{y}$ to the difference of the two sides for $k$ gives the difference for $k+1$, so the difference for $k$ is a constant, and a constant carrying the factor $e^{S_0/\hbar}$ vanishes.
\end{remark}

\begin{remark}[The case $r=1$]\label{rem:r1}
In the case $r=1$, the stable correlators vanish and $\psi^{(1,s)}=e^{S_0/\hbar}$. We define $\psi_k:=x^{k-1}\psi^{(1,s)}$ for any $k\in\mathbb Z$. Since $x=z$, we have $\psi_k = e^{S_0/\hbar} z^{k-1}$, and the statement of \cref{lem:formofpsi} holds trivially.
\end{remark}

For all admissible $(r,s)$, we  define dual versions of the $\psi_k$, where we flip the sign of $\hbar$:
\[
	\psi_k^* := \psi_k|_{\hbar \to -\hbar}, \qquad k \in \mathbb Z.
\]
Now we remove the unstable leading term from the $\psi_k$ to define
\[
	\phi_k := \exp( -\hbar^{-1} S_0(z)) \sqrt{r z^{r-1}} \psi_k \in z^{k-1} ( 1 + \hbar z^{-s} \mathbb C[\![ \hbar z^{-s} ]\!] ) , \qquad k \in \mathbb Z.
\] We also define the duals $\phi_k^* :=\phi_k|_{\hbar \to -\hbar} $ by flipping the sign of $\hbar$. 

\begin{definition}\label{def:W}
	Define $\mathbb W_{r,s} $ to be the point on the Sato Grassmannian spanned by the basis vectors $\set{\phi_k}_{k \geq 1}$ over the field $\mathbb C(\!(\hbar)\!)$.
\end{definition} 

In \cref{sec:KP}, we will identify the KP $\tau$-function associated to this point  $\mathbb W_{r,s} $ with the generating function $Z^{r,s}$ of the Bouchard--Eynard topological recursion correlators on $C_{r,s}$. 

We conclude this section by pointing out two operators acting on the $\psi_k$ that preserve the point $\mathbb W_{r,s}$. Such operators are usually referred to as \emph{Kac--Schwarz} operators \cite{KS91}.
\begin{lemma}\label{lem:KS}
The  point $\mathbb W_{r,s}$ is stable under multiplication by $x$ and under the conjugated Euler operator 
\[
E := e^{-S_0/\hbar}\sqrt{rz^{r-1}}\;x\hbar\partial_x\;\big(\sqrt{rz^{r-1}}\big)^{-1}e^{S_0/\hbar}
   =\frac{\hbar}{r}\,z\partial_z+z^s-\hbar\,\frac{r-1}{2r}\,.
\]
\end{lemma}
\begin{proof}
	Multiplication by $x$ on $\psi_k$ always shifts the index $k$ up; for $s<r$, the second equation of \eqref{eq:psidef_allk} gives
	\begin{equation}\label{eq:xtimesphi}
		x \phi_k =  \phi_{k+r} + \hbar \bigg \lceil \frac{k}{r-s} \bigg \rceil \phi_{k+r-s}.
	\end{equation}  As for the operator $E$, equations \eqref{eq:psidef_allk}  give
	\[
		E \phi_k = \phi_{k+s} + \hbar \bigg\lceil \frac{k-r+s}{r-s} \bigg\rceil  \phi_k,
	\] after removing the prefactor  $e^{-S_0/\hbar}\sqrt{rz^{r-1}}$. For $s=r+1$ with $r \geq 2$, \cref{eq:xpsi_Airy} gives instead
	\[
		x\phi_k=\phi_{k+r}-(k-1)\,\hbar\,\phi_{k-1},\qquad E\phi_k=\phi_{k+s}-k\,\hbar\,\phi_k,
	\]
	and $\phi_0$ does not appear in $x\phi_1$. For $r=1$, we have $\phi_k = z^{k-1}$, which gives $x\phi_k=\phi_{k+1}$ and $E\phi_k=\phi_{k+s}+(k-1)\,\hbar\,\phi_k$. Hence, in all cases, both operators preserve $\mathbb W_{r,s}$.
\end{proof}
Stability under multiplication by $x = z^r$ means that the associated $\tau$-function is independent of the times $t_{rk}$ for $k\geq1$. Therefore $\mathbb W_{r,s}$ gives a $\tau$-function of the $r$-KdV hierarchy (which is a reduction of the KP hierarchy). 

 We have the following alternative description of the  point $\mathbb W_{r,s}$, which will turn out to be useful later.

\begin{lemma}\label{lem:basisforW}
The Sato point $\mathbb W_{r,s}$ can be expressed as 
\[
	\mathbb W_{r,s} = \mathbb C(\!(\hbar)\!) [x] \langle \phi_1,\ldots, \phi_r \rangle.
\]
\end{lemma} 
\begin{proof}
	For $s<r$, \cref{eq:xtimesphi} defines a triangular change of basis between $\{x^a \phi_{k}\}_{a \geq 0, 1 \leq k \leq r }$ and $\{\phi_k\}_{k\geq 1}$. For $s=r+1$, the analogous relation in the proof of \cref{lem:KS} does the same. For $r=1$, we have $\phi_k = x^{k-1}\phi_1$ by definition.
\end{proof}

This lemma means that  $\{x^a \phi_{k}\}_{a \geq 0, 1 \leq k \leq r }$ also gives a basis of normalised vectors for the point $\mathbb W_{r,s}$, since 
\[
	x^a \phi_{k} \in  z^{k-1 + ar} ( 1 + \hbar z^{-s} \mathbb C[\![ \hbar z^{-s} ]\!] ).
\]

\subsection{Uniqueness of multi-differentials corresponding to $\mathbb W_{r,s}$}
\label{ssec:loop_equations}

The goal of this section is to prove that a KP integrable collection of multi-differentials whose $\tau$-function corresponds to the point $\mathbb W_{r,s}$ on the Sato Grassmannian is unique if it exists, and coincides with the $\omega_{g,n}^{(r,s)}$ constructed by the Bouchard--Eynard topological recursion.  We do this by deriving loop equations from the wave functions corresponding to $\mathbb W_{r,s}$, whose solution is known to be unique by \cite{BBCCN24}.

\subsubsection{Loop equations}
We start with a brief introduction to the higher loop equations considered in \cite{BBCCN24} for the admissible $(r,s)$ spectral curves. We use the notations and conventions of \cite{BBCKS25}. We begin by introducing certain combinations of the correlators $\omega_{g,n}$.

\begin{definition}\label{def:loopeqE}
Let $\omega$ be a system of correlators on $C_{r,s}$.  For $i\ge1$ and $g\ge0$, $n\ge0$ the \emph{$i$-disconnected, $n$-connected correlator} is
\[
  \mathcal W_{g,i,n}(Z;z_{[n]}):=\sum_{\substack{\mathbf L\vdash Z\\ \bigsqcup_{L\in\mathbf L}N_L=[n]\\
  i+\sum_L(g_L-1)=g}}\ \prod_{L\in\mathbf L}\omega_{g_L,|L|+|N_L|}(L,z_{N_L}),
\]
summed over set partitions $\mathbf L$ of the $i$-element set $Z$, where $\omega_{0,1}$ and $\omega_{0,2}$ are included.  For $x$ near $0$ put
\[
  \mathcal E^{(i)}_{g,n}(x;z_{[n]}):=\sum_{\substack{Z\subseteq x^{-1}(x(z))\\|Z|=i}}\mathcal W_{g,i,n}(Z;z_{[n]}),
\]
a meromorphic $i$-differential in $x$. 
\end{definition}

With these definitions, we can state the abstract loop equations.
\begin{definition}
A system of correlators  $\omega_{g,n}$  on $C_{r,s}$  satisfies the \emph{abstract loop equations} at $z=0$ if, for all $g,n$ with $2g-2+(n+1)>0$ and all $1\le i\le r$,
\begin{equation}\label{eq:ALE}
  \mathcal E^{(i)}_{g,n}(x;z_{[n]})=O\Big(x^{1+\lfloor s(i-1)/r\rfloor}\Big(\frac{dx}{x}\Big)^i\Big)
  \qquad(x\to0).
\end{equation}
\end{definition}

These loop equations are derived in \cite{BBCCN24} by constructing Airy structures coming from representations of the $\mathcal W(\mathfrak{gl}_r)$ algebra, which correspond to the $(r,s)$ curves. The exponents appearing in the loop equations correspond to the modes of the $\mathcal W$-algebra. The following theorem shows that the Bouchard--Eynard topological recursion constructs a unique system of correlators that satisfies the abstract loop equations.

\begin{theorem}[{ \cite[Theorem 5.32 and Appendix C]{BBCCN24}}]\label{thm:LEuniqueness}
Let $(r,s)$ be admissible.  Then there exists a unique system of correlators on $C_{r,s}$ that satisfies the abstract loop equations at $z=0$ and has poles only on $ \bigcup_{i} \left\{z_i = 0\right\}$. This system consists of the correlators $\omega_{g,n}^{(r,s)}$ constructed by the Bouchard--Eynard topological recursion on $C_{r,s}$.
\end{theorem}
For $r=1$, the statement is immediate: the loop equation \eqref{eq:ALE} with $i=1$ says that the stable correlators are holomorphic at $z=0$, and hence they vanish.

\subsubsection{Loop equations from KP integrability}
We consider a system of correlators $\omega_{g,n}$ on the curve $C_{r,s}$ for admissible $(r,s)$ that is KP integrable with Sato point $\mathbb W_{r,s}$. A system of correlators with a given Sato point is unique if it exists: its $\tau$-function $Z_{o,w}$ is determined by the Sato point, and a meromorphic differential is determined by its expansion at any point. 

This brings us to the main theorem of this section.

\begin{theorem}[Uniqueness for correlators corresponding to $\mathbb W_{r,s}$]\label{thm:Wrsunique}
Let $\omega_{g,n}$ be a system of correlators on the admissible $(r,s)$ spectral curve $C_{r,s}$  that is KP integrable at $o$ with Sato point $\mathbb W_{r,s}$. Assume furthermore that the $\omega_{g,n}$ have poles only on $ \bigcup_{i} \left\{z_i = 0\right\}$.  Then $\omega_{g,n} $ is constructed by the Bouchard--Eynard topological recursion on $C_{r,s}$, i.e., $\omega_{g,n}= \omega_{g,n}^{(r,s)} $. 
\end{theorem}

The proof closely follows the arguments of \cite{BCGS26}, which in turn build on the techniques of \cite{BEM18}, so we will be brief and point out only the main differences from the proof given there. Essentially the only difference in our setting  compared to \cite{BCGS26} is that the matrix of the differential system in \cite{BCGS26} has additional terms of order $\hbar$ along the diagonal, compared to the matrix $\mathcal D$ of the differential system $\hbar \partial_x \Psi = \mathcal D \Psi$ of \cref{lem:matrixODE} (see \cref{rem:BCGScomparison}).

Let us use the following notation:
\[
	\mathcal E^{(i)}_n(x;z_{[n]};\hbar) := \sum_{g \geq 0} \hbar^{2g-i+n} \mathcal E^{(i)}_{g,n}(x;z_{[n]}).
\]
The idea of the proof is to start by expressing the $\omega_{n}$, up to the sign $(-1)^n$, as connected determinants of a Baker--Akhiezer kernel that is built out of the wave functions $\psi_k$ for the Sato point $\mathbb W_{r,s}$. This is an alternative formulation of KP integrability for a collection of multi-differentials \cite[Lemma 3.1]{ABDKS23b}. Then by using various algebraic tricks along with the explicit differential system $\hbar \partial_x \Psi = \mathcal D \Psi$ of \cref{lem:matrixODE}, we can write a characteristic polynomial expression for the combination $\sum_{i=0}^r(-1)^{i+n}(y dx (z))^{r-i} \mathcal E^{(i)}_n(x;z_{[n]};\hbar)$, which will let us extract the poles of $\mathcal E^{(i)}_n(x;z_{[n]};\hbar)$, and consequently the loop equations.  

The characteristic polynomial expression reads as follows.
\begin{proposition}
	We have the following formula:
	\begin{equation}\label{eq:characteristic}
		\sum_{i=0}^r(-1)^{i+n}(y dx (z))^{r-i} \mathcal E^{(i)}_n(x;z_{[n]};\hbar) = (-1)^n [\eta_1\cdots\eta_n] \det \left( y dx (z) \operatorname{Id}_{r\times r} - \frac{1}{\hbar} \mathcal D dx + \widetilde{\mathcal A}_n(z;z_{[n]};\hbar,\eta)  \right),
	\end{equation}
	 where $\widetilde{\mathcal A}_n(z;z_{[n]};\hbar,\eta) $ is a matrix constructed from the wave functions $\psi_1,\ldots,\psi_r$, which is regular as $z \to 0$. It depends on the formal parameters $\eta_1,\ldots, \eta_n$ and we take the coefficient of $\eta_1\cdots\eta_n$ in the determinant.
\end{proposition}
\begin{proof}
	This statement is the adaptation of \cite[Proposition 4.11]{BCGS26}, which in turn is a special case of \cite[Theorem 4.3]{BEM18}. The proof follows the logic of Section 4.2 in \textit{loc. cit.} The only difference that we should point out is that the matrix $\mathcal D$ there has terms of order $\hbar$ along the diagonal as compared to our matrix $\mathcal D$ (\cref{rem:BCGScomparison}). This means that the Baker--Akhiezer kernel in our case is 
	\[
		K(z_1,z_2;\hbar) = \frac{\sqrt{dx_1 dx_2}}{x_1-x_2} \left(\sum_{k=1}^{r} \psi^*_{r+1-k}(z_1) \psi_k(z_2)\right),
	\] in contrast with \cite[Proposition 4.4]{BCGS26}. The subsequent calculations there do not depend on the explicit expression for the Baker--Akhiezer kernel, and go through with minimal changes. As in \cite{BCGS26}, the roles of $\psi_k$ and $\psi^*_k$ in $K$ are exchanged with respect to \cite{ABDKS23b}, so $K$ is the Baker--Akhiezer kernel of the dual $\tau$-function \cite[Section 3.6]{ABDKS23b}. Its connected determinants are therefore the correlators $(-1)^n\omega_{g,n}$; for instance, the diagonal limit of $K$ produces $-\hbar^{-1}y\,dx$. Replacing $\omega_{g,n}$ by $(-1)^n\omega_{g,n}$, including $\omega_{0,1}$, multiplies $\mathcal E^{(i)}_{g,n}$ by $(-1)^{i+n}$, which is the sign on the left-hand side of \eqref{eq:characteristic}.
\end{proof}

With this proposition in hand, we can give the proof of \cref{thm:Wrsunique}.

\begin{proof}[Proof of \cref{thm:Wrsunique}]
The proof is an analysis of the poles of the right-hand side of \cref{eq:characteristic} as $z \to 0$. Since each element of $\widetilde{\mathcal A}_n$ is regular as $z \to 0 $, we only need to analyse the poles of 
\[
	\det\left( y dx (z) \operatorname{Id}_{r\times r} - \frac{1}{\hbar} \mathcal D dx \right) = \left(y(z)^r - \frac{1}{\hbar^{r}x(z)^{r-s}} \right) (dx(z))^r ,
\] 
where we get the equality by a direct evaluation of the determinant. Comparing this with the left-hand side of \eqref{eq:characteristic} (the signs $(-1)^{i+n}$ play no role in these bounds), we find that $\mathcal E^{(i)}_n = O\Big(\left(ydx(z)\right)^i\Big) = O\Big(z^{s i} \Big(\frac{dx(z)}{x(z)}\Big)^i\Big) $ for $ i=1,\ldots, r-1$. Since $\mathcal E^{(i)}_n$ is a function of $x(z)$ times $(dx/x)^i$ by construction, this gives $\mathcal E^{(i)}_n = O\big(x^{\lceil si/r \rceil} (dx/x)^i\big)$, and since $\lceil si/r \rceil   = \lfloor (si-1)/r \rfloor + 1 \geq \lfloor s(i-1)/r \rfloor + 1 $, we get the desired behaviour \eqref{eq:ALE}. As for $\mathcal E^{(r)}_n$, it has the   behaviour $\mathcal E^{(r)}_n = O(x^{s-r} (dx)^r) $, and since $s-r \geq s-r + 1 + \lfloor(-s/r)\rfloor$, it also satisfies the abstract loop equations \eqref{eq:ALE}.

Finally, to conclude the proof, we use the uniqueness of solutions to the abstract loop equations \cref{thm:LEuniqueness}. 
\end{proof}

The only missing ingredient for proving that the Bouchard--Eynard correlators $\omega_{g,n}^{(r,s)}$ on the admissible $(r,s)$ curves are KP integrable with Sato point $\mathbb W_{r,s}$ is the existence of differentials satisfying the hypotheses of \cref{thm:Wrsunique}.

\section{Universal \texorpdfstring{$x-y$}{x-y} duality for \texorpdfstring{$(r,s)$}{(r,s)} curves}
\label{sec:xyswap}

In this section, we prove that under the $x-y$ duality, the Sato point $\mathbb W_{r,s}$ is mapped to $\mathbb W_{r-s,s}$ for the choice of $x$ and $y$ defining the $(r,s)$ spectral curve $C_{r,s}$.

\subsection{\texorpdfstring{$x-y$}{x-y} swap on the spectral curve}
\label{ssec:swapcurve}
Let us begin by understanding the effect of the $x-y$ swap on the spectral curve $C_{r,s}$. Let $(r,s)$ be admissible with $r>s$ or $r=s-1$. Then, the swapped curve $C^{\vee}_{r,s}$ is defined by the data
\[
	\Sigma = \mathbb P^1_z, \qquad x^\vee = z^{-\overline{r}}, \qquad y^\vee = z^r,\qquad \omega_{0,2} = \frac{dz_1 dz_2}{(z_1-z_2)^2},
\] where we define $\overline r := r-s$. Consider the transformation 
\begin{equation}\label{eq:transformation}
	x^\vee \mapsto u = (x^\vee)^{-1}, \qquad y^\vee \mapsto v = y^\vee (x^\vee)^2.
\end{equation}
Then $\omega_{0,1} = y^\vee  d x^\vee = - v\, du $, and we recognise this transformed spectral curve (with $\omega_{0,2}$ unchanged) as the spectral curve $C_{\overline r,s}$ up to the minus sign of $\omega_{0,1}$:
\[
	\Sigma = \mathbb P^1_z, \qquad u = z^{\overline{r}}, \qquad v = z^{s-\overline{r}},\qquad \omega_{0,1} = -v du, \qquad \omega_{0,2} = \frac{dz_1 dz_2}{(z_1-z_2)^2}.
\] 
For $s < r $, notice that $(r,s)$ is admissible if and only if $(\overline r,s)$ is admissible. Since the Bouchard--Eynard topological recursion depends only on  $\omega_{0,1}$, $\omega_{0,2}$ and the local deck transformations of $x$ near the ramification points, the transformation \eqref{eq:transformation} leaves the correlators it produces unchanged. Therefore, the Bouchard--Eynard topological recursion correlators of the swapped curve $C^{\vee}_{r,s}$ are $(-1)^n \omega_{g,n}^{(\overline r,s)}$, where we recall that $\omega_{g,n}^{(\overline r,s)}$ are the Bouchard--Eynard topological recursion correlators on $C_{\overline r,s}$. The extra sign is due to the sign of $\omega_{0,1}$. 

The main idea that we will pursue in the next section to prove KP integrability is to iterate the swap on an admissible $(r,s)$ curve. This gives the sequence $r \mapsto r-s$ with $s$ fixed. We have two possible outcomes:
\begin{itemize}
	\item if $r \equiv 1 \pmod s$, it ends at the $(1,s)$ curve which is unramified.
	\item if $r \equiv -1 \pmod s$ and $s \geq 2$, it ends at the $(-1,s)$ curve which is unramified. 
\end{itemize}
For example, $(3,1) \to (2,1) \to (1,1)$ and $(8,3) \to (5,3) \to (2,3) \to (-1,3)$.

In the remainder of this paper, we will encounter both $C_{ r,s}$ and $C_{\overline r,s}$, and hence we introduce some specific notation in order to avoid confusion.  For the curve $C_{\overline r,s}$, we use the notation
\[
	\Sigma = \mathbb P^1_\zeta, \qquad u=\zeta^{\overline r} , \qquad v=\zeta^{s-\overline r}, \qquad \omega_{0,1} = v du = \overline r \, \zeta^{s-1} d\zeta, \qquad \omega_{0,2} = \frac{d\zeta_1 d\zeta_2}{(\zeta_1-\zeta_2)^2}.
\] 
On this curve, we define $\overline S_0(\zeta)=\tfrac{\overline r}{s}\zeta^s$ and the quantisation  $\hat v=\hbar\,\frac{d}{du}$. We also denote the wave functions and basis vectors of the point $\mathbb W_{\overline r, s}$ by  $\overline \psi_k$ and $\overline \phi_k$ respectively.

\subsection{\texorpdfstring{$x-y$}{x-y} swap on wave functions} 
In this section, we find the point on the Sato Grassmannian that corresponds to the $x-y$ swap of a KP integrable collection of  differentials $\omega$ corresponding to the Sato point $\mathbb W_{r,s}$, where we choose $x,y$ to be the ones of the $(r,s)$ curve $C_{r,s}$.

We start with the following notation. Let $\overline{\mathcal F}$ be the space of formal series $\psi=e^{\overline S_0(\zeta)/\hbar}\zeta^{a-(\overline r-1)/2} \phi$, with $a\in\mathbb Z$ and $\phi \in\C[\![\hbar\zeta^{-s}]\!]$. For example, the wave functions $\overline \psi_k$ of the point $\mathbb W_{\overline r,s}$ are elements of $\overline{\mathcal F}$. This space  is preserved by multiplication by $u^{\pm 1}$ and by $\hat v$.  Now we introduce the transformations on the wave functions defined in \cite[Section 3]{ABDKS23b} that correspond to the $x-y$ swap. 

\begin{definition}
	For any $\psi\in\overline{\mathcal F}$ define
\begin{equation}\label{eq:Ldef}
  \mathcal L[\psi](z):=\int\psi(\zeta)\,e^{x(z)x^\vee(\zeta)/\hbar}\,\frac{dx^\vee(\zeta)}{\sqrt{2\pi\hbar}} ,
\end{equation}
as a formal saddle-point  integral. 
\end{definition}

The integral of \cref{eq:Ldef} is defined as a formal saddle-point integral. To be precise, let $\theta(\zeta)$ (\emph{the phase}) be an analytic function near a non-degenerate critical point $\zeta_c$, and let $F(\zeta)$ be a formal power series in $\hbar$ whose coefficients are analytic near $\zeta_c$. Define $R(\tau) := \theta(\zeta_c + \tau) - \theta(\zeta_c) -\frac{1}{2} \theta''(\zeta_c) \tau^2$, which is of order $O(\tau^3)$. Then, we define the formal saddle-point integral
\begin{equation}
\label{eq:defintegral}
	\int F(\zeta)\, e^{\theta(\zeta)/\hbar} \frac{d \zeta}{\sqrt{2\pi\hbar}} := e^{\theta(\zeta_c)/\hbar} (-\theta''(\zeta_c))^{-1/2} \sum_{m \geq 0} (2m-1)!! \bigg( \frac{\hbar}{-\theta''(\zeta_c)} \bigg)^m \! [\tau^{2m}] \left(F(\zeta_c + \tau) e^{R(\tau)/\hbar}\right).
\end{equation} In other words, we expand the phase $\theta(\zeta)$ near the critical point, expand the exponential as a Taylor series near the critical point, and treat the resulting integrals as formal Gaussian integrals.

The phase of the integrand in \cref{eq:Ldef} is $\theta_z(\zeta)=z^r\zeta^{-\overline{r}}+\frac{\overline{r}}{s}\zeta^s$, and its derivative is $\partial_\zeta\theta_z(\zeta) =\overline{r}\zeta^{s-1-r}\big(\zeta^{r}-z^r\big)$. Hence we have the following three observations:
\begin{itemize}
\item the critical points are $\zeta = \exp(2\pi \mathbf ia /r)z$ where $1\leq a \leq r$;
\item the critical value at $\zeta = z$ is $\frac rsz^s=S_0(z)$;
\item the second derivative there is $\theta_z''(z)=r\, \overline{r} \,z^{s-2}$, so for $z \neq 0$, all the critical points are non-degenerate.
\end{itemize} 
We always expand around the critical point  $\zeta = z$. Expanding around another  critical point, say $\zeta_c = \exp(2\pi \mathbf i a /r)z$ is equivalent to considering the transform $\mathcal L[\psi](\exp(2\pi \mathbf i a /r) z)$ (where we still expand around $\zeta = z$).

\begin{remark}
	The transformation $\mathcal L$ can be viewed as  a formal Laplace transform:
	\[
		\mathcal L [ \psi](z) = \int  \psi \, e^{x(z) x^\vee /\hbar } \frac{d x^\vee}{\sqrt{2\pi\hbar}},
	\] in the variable $x^{\vee}$, applied to the function $\psi$ (which is viewed as a multi-valued function of $x(z)$).
\end{remark}

Next, we show that the images of wave functions for $\mathbb W_{\overline r,s}$ (in the variable $\zeta$) under $\mathcal L$ have the leading behaviour of wave functions for $\mathbb W_{r,s}$ (in the variable $z$). More precisely, we have the following lemma.

\begin{lemma}\label{lem:imageL}
For $\psi  = e^{\overline S_0(\zeta)/\hbar} \zeta^{a-(\overline{r}-1)/2} \phi$ with $\phi \in 1 + \hbar \zeta^{-s} \C[\![\hbar\zeta^{-s}]\!]$, 
\[
	\mathcal L[\psi] \in c \, e^{S_0(z)/\hbar} z^{a-\overline{r}-(r-1)/2} \big(1+ \hbar z^{-s} \C[\![\hbar z^{-s}]\!]\big),
\]
where $c := -\overline r \, (-r\,\overline r)^{-1/2}$ is a non-zero constant.
\end{lemma}
\begin{proof}
	The phase of the integrand $\theta_z(\zeta)$ at the critical point $\zeta = z$ is $ z^{r-\overline{r}} + \frac{\overline{r}}{s} z^s = S_0(z)$. The second derivative $\theta_z''(z)=r \, \overline{r} \, z^{s-2}$, and hence the leading term is 
	\[
	z^{a-(\overline{r}-1)/2} \frac{dx^\vee\!}{d\zeta}(z) (-\theta_z''(z))^{-1/2} = c \,  z^{a-\overline{r}-(r-1)/2}. \qedhere
	\] 
\end{proof}

By this lemma, $\mathcal L$ sends the elements $u \, \overline \psi_k$, which correspond to a basis of $\mathbb W_{\overline r,s}$, to elements that have the same leading behaviour as the $\psi_{k}$, which correspond to a basis of $\mathbb W_{r,s}$, up to a non-zero constant. In general, the $u \, \overline \psi_k$ are not mapped to multiples of the $\psi_{k}$ themselves. Nevertheless, the main theorem of this section implies that the point $\mathbb W_{\overline{r},s}$ is mapped to the point $\mathbb W_{r,s}$. Before stating it, we prove certain crucial properties of the transformation $\mathcal L$.

\begin{lemma}\label{lem:propertiesofL}
For $\psi\in\overline{\mathcal F}$, we have 
\[
  \textup{(L1)}\quad \hat{y} \, \mathcal L[\psi]=\mathcal L[u^{-1}\psi],\qquad\qquad
  \textup{(L2)}\quad x\,\mathcal L[\psi]=\mathcal L\big[u^2\hat v \, \psi\big].
\]
Hence $P\,\mathcal L[\psi]=\mathcal L[\sigma(P)\psi]$ for every $P\in\C\langle\hat x,\hat y\rangle$, where  $\sigma$ is the algebra homomorphism determined by
\[
  \sigma(\hat y)=u^{-1},\qquad\sigma(\hat x)=u^2\hat v ,
\]
which respects the Weyl relation: $[u^{-1},u^2\hat v]=\hbar=[\hat y,\hat x]$.
\end{lemma}
\begin{proof}
The relation $\textup{(L1)}$ follows directly by differentiation inside the integral. As for  $\textup{(L2)}$, we have $x e^{x x^\vee/\hbar} = \hbar \partial_{x^\vee} e^{x x^\vee/\hbar}$. Then, we integrate by parts (which is allowed with vanishing boundary terms, since we have formal Gaussian integrals) and use $-\partial_{x^\vee} = u^2 \partial_u$. 
\end{proof}

Finally, we are ready to prove the main theorem.

\begin{theorem}\label{thm:Lonpsi}
	Let $(r,s)$ be admissible with $s<r$. For any $k \in \mathbb Z$, let $m$ denote the integer in $\{1,\ldots,\overline{r}\}$ that is congruent to $k$ modulo $\overline{r}$. Then, we have
	\[
		\mathcal L\big[u^{\lceil k/\overline{r} \rceil} \overline \psi_{m}\big] = C \, \psi_k,
	\] for a non-zero constant $C \in \mathbb C^{*}$.
\end{theorem}
\begin{proof}
    Notice that $k$ can be expressed in terms of $m$ as $ k= m + (\lceil k/\overline{r} \rceil -1) \overline{r}$. For the proof, let us use the notation $\widetilde {\psi}_k :=  \mathcal L\big[u^{\lceil k/\overline{r} \rceil} \overline  \psi_{m}\big] $. Then, $\widetilde{\psi}_k$ satisfies the following equation:
    \begin{equation}
        \hat{y} \widetilde{\psi}_k = \mathcal L\big[u^{\lceil k/\overline{r}  \rceil -1} \overline{\psi}_{m}\big] = \widetilde{\psi}_{k-\overline{r}},
    \end{equation} where the first equality follows from the relation \textup{(L1)} of \cref{lem:propertiesofL}. If we multiply by $x$, we get from relation \textup{(L2)} that 
    \begin{equation*}
        x \widetilde{\psi}_k = \mathcal L\big[u^2 \hat{v} u^{\lceil k/\overline{r} \rceil} \overline{\psi}_{m}\big] = \hbar \lceil k/\overline{r} \rceil \widetilde{\psi}_{k+\overline{r}} + \mathcal L\big[  u^{\lceil k/\overline{r} \rceil + 2} \hat{v} \overline{\psi}_{m}\big].
    \end{equation*} 
    We claim that $\mathcal L\big[  u^{\lceil k/\overline{r} \rceil + 2} \hat{v} \overline{\psi}_{m}\big] = \widetilde{\psi}_{k+r}$. This follows from three different cases.

    \textit{Case 1} If $1 \leq m \leq \overline{r}-s$, we get $\lceil (k+r)/\overline{r} \rceil =  \lceil k/\overline{r} \rceil  + 1 $. Using the  first equation of \eqref{eq:matrixODEincomponents} gives
    \[
        \mathcal L\big[  u^{\lceil k/\overline{r} \rceil + 2} \hat{v} \overline{\psi}_{m}\big] = \mathcal  L\big[  u^{\lceil k/\overline{r} \rceil + 1}  \overline{\psi}_{m+s}\big] = \widetilde{\psi}_{k+r}.
    \]  

    \textit{Case 2} If $ \overline{r}-s+1 \leq m \leq \overline{r}$ and $s < \overline{r}$, we have $\lceil (k+r)/\overline{r} \rceil =  \lceil k/\overline{r} \rceil  + 2 $.  We use the first equation of \eqref{eq:psidef_allk} to get
    \[
        \mathcal L\big[  u^{\lceil k/\overline{r} \rceil + 2} \hat{v} \overline{\psi}_{m}\big] = \mathcal  L\big[  u^{\lceil k/\overline{r} \rceil + 2}  \overline{\psi}_{m-\overline{r}+s}\big] = \widetilde{\psi}_{k+r}.
    \] 

    \textit{Case 3} If  $ \overline{r}-s+1 \leq m \leq \overline{r}$ and $s \geq \overline{r}$, we must have $\overline{r} = s-1$ or $\overline{r}=1$ by admissibility. Therefore we have the following two subcases. First, consider $\overline{r}=s-1$. Then, we have $\hat{v} \overline{\psi}_{m} = \overline{\psi}_{m+1}$ for $m < \overline{r}$ and the computation of Case 2 applies verbatim.  As for $m=\overline{r}$, we have $\hat{v} \overline{\psi}_{\overline{r}} = u  \overline{\psi}_{1}$, and we get 
    \[
        \mathcal L\big[  u^{\lceil k/\overline{r} \rceil + 2} \hat{v} \overline{\psi}_{\overline{r}}\big] = \mathcal  L\big[  u^{\lceil k/\overline{r} \rceil + 3}  \overline{\psi}_{1}\big] = \widetilde{\psi}_{k+r}.
    \] Second, let $\overline{r}=1$. Then we have $\hat{v} \overline{\psi}_1 = u^{s-1} \overline{\psi}_1 $, and the claim holds.

    Therefore, we see that $\widetilde{\psi}_k$ satisfies the same set of relations as $\psi_k$ in \cref{eq:psidef_allk}. In particular, this means that $\widetilde{\psi}_1,\ldots,\widetilde{\psi}_{r}$ satisfy the matrix differential system of \cref{lem:matrixODE}, and hence $\widetilde{\psi}_1$ is a solution to the quantum curve $\mathsf P_{r,s} (\hat x, \hat y  ) \widetilde \psi_1 = \widetilde \psi_1$. However, by \cref{lem:imageL}, $\widetilde \psi_1$ is a non-zero constant multiple of an element of $\frac{\exp( \hbar^{-1} S_0(z)) }{\sqrt{r z^{r-1}}} \,(1 + \hbar z^{-s} \C[\![\hbar z^{-s}]\!])$, and the quantum curve has a unique WKB solution of that form. Hence, $\widetilde \psi_1 = C \psi_1$ for a non-zero constant $C$ (which can be determined by looking at the asymptotic behaviour). Since all the other $\widetilde \psi_k$ can be expressed as differential operators acting on $\widetilde \psi_1$, we get $\widetilde \psi_k = C \psi_k$ for all $k \in \mathbb Z$. This concludes the proof.
\end{proof}

\subsection{\texorpdfstring{$x-y$}{x-y} swap on basis vectors}

Let us define a map that acts directly on the space $\mathbb C(\!(\hbar)\!)(\!(\zeta^{-1})\!)$, and therefore on the  vectors $\overline{\phi}_k$ spanning $\mathbb W_{\overline r,s}$, by stripping away the prefactors.

\begin{definition}
 Define the  map $T : \mathbb C(\!(\hbar)\!)(\!(\zeta^{-1})\!) \to \mathbb C(\!(\hbar)\!)(\!(z^{-1})\!)$  by
\[
	T[\zeta^n] := \sqrt{-r/\overline r} \, e^{-S_0(z)/\hbar} z^{(r-1)/2} \mathcal L \big[u \, e^{\overline S_0(\zeta)/\hbar} \zeta^{n -(\overline r-1)/2} \big],
\] for any  $n \in \mathbb Z$, where we recall that $u = \zeta^{\overline r}$, and the branch of the square root is chosen such that $\sqrt{-r/\overline r} = c^{-1}$, with $c$ the constant of \cref{lem:imageL}. Extending linearly to any formal power series $f \in \mathbb C(\!(\hbar)\!)(\!(\zeta^{-1})\!) $ defines the map $T$ in general. The extension  is well-defined since  $T[\zeta^n]\in z^n \, (1 + \hbar z^{-s} \mathbb C[\![\hbar z^{-s}]\!]) $  by \cref{lem:imageL}, and therefore every coefficient of $z^p$ in $T[f]$ is a finite sum.
\end{definition}
The prefactor $\sqrt{-r/\overline r}$ is introduced  to match the definition of $T$ given in \cref{thm:ABDKSKP_explicit}. Note that this map $T$ is invertible since $T-\operatorname{Id}$ strictly lowers the degree in $z$. Moreover, both $T$ and $T^{-1}$ preserve the big cell of the Sato Grassmannian. 

With this setup, we have the following corollary of \cref{thm:Lonpsi}.

\begin{corollary}\label{cor:TonW}
	The map $T$ takes the point $\mathbb W_{\overline r,s}$ of the Sato Grassmannian to the point $\mathbb W_{r,s}$:
	\[
		T[\mathbb W_{\overline r,s}] = \mathbb W_{r,s}.
	\]
\end{corollary}
\begin{proof}
    From \cref{lem:basisforW}, we know that the collection of vectors $u^p \overline \phi_m(\zeta)$ for $m \in [\overline r]$ and $p \geq 0$ span the Sato point $\mathbb W_{\overline r,s}$. If we apply $T$ to the basis vector $u^p \overline \phi_m(\zeta)$, we get
    \begin{equation}
    \begin{aligned}
        T[u^p \overline \phi_m(\zeta)] &= \sqrt{-r/\overline r} \, e^{-S_0(z)/\hbar} z^{(r-1)/2} \mathcal L \big[u \, e^{\overline S_0(\zeta)/\hbar} \zeta^{-(\overline r-1)/2}  u^p \overline \phi_m(\zeta) \big] \\
        &= \sqrt{-r/\overline r} \, \sqrt{\overline r} \,  e^{-S_0(z)/\hbar} z^{(r-1)/2} \mathcal L \big[u^{p+1} \, \overline \psi_m(\zeta) \big] \\
        &= \sqrt{-r/\overline r} \, \sqrt{\overline r} \,  C \, e^{-S_0(z)/\hbar} z^{(r-1)/2} \psi_{m+p \overline r}(z) \\
        &= C' \phi_{m+p\overline r}(z),
        \end{aligned}
    \end{equation} where we used the relationship between the $\phi_k$ and $\psi_k$ to get the second and last equalities, and \cref{thm:Lonpsi} to get the third equality. Here $C' := \sqrt{-r/\overline r} \, \sqrt{\overline r/r} \; C$ is a non-zero constant. This concludes the proof since the set $\phi_{m+p\overline r}(z)$  for $m \in [\overline r]$ and $p \geq 0$ is a basis for $\mathbb W_{r,s}$.
\end{proof}

\section{\texorpdfstring{$x-y$}{x-y} duality and integrability}
\label{sec:KP}

In this section, we prove our  main results. First, the Bouchard--Eynard topological recursion correlators on the $(r,s)$ curves and $(r-s,s)$ curves are exchanged by $x-y$ duality, up to the sign $(-1)^n$. Second, the Bouchard--Eynard topological recursion correlators on the $(r,s)$ curves are KP integrable, and in fact give an $r$-KdV $\tau$-function.

The following result will let us run an inductive argument on $r$.

\begin{proposition}\label{prop:induction}
    Let $(r,s)$ be admissible with $s<r$, and assume that the system of correlators $\left\{\omega_{g,n}^{(\overline r,s)} \right\}_{g,n} $ defined by the Bouchard--Eynard topological recursion on the admissible curve  $ C_{\overline r,s}$ is KP integrable with the Sato point $\mathbb W_{\overline r,s}$. Denote the Bouchard--Eynard topological recursion correlators on  $C_{r,s}$ by $\omega_{g,n}^{(r,s)} $. Then,
    \begin{enumerate}
    \item the correlators $\omega_{g,n}^{(r,s)} $ and $\omega_{g,n}^{(\overline r,s)} $ are related by  $x-y$ duality:
    \[
       \omega_{g,n}^{(r,s)} =   \left( (-1)^n\,\omega_{g,n}^{(\overline r,s)} \right)^{\vee (y,x)},
    \] with $x = z^r$ and $y = z^{s-r}$;
    \item the system of correlators $\left\{\omega_{g,n}^{(r,s)} \right\}_{g,n}$ is KP integrable  with Sato point $\mathbb W_{r,s}$.
    \end{enumerate}
\end{proposition}
\begin{proof}
    \textit{Step 1: $x-y$ duality and KP integrability}. By \cref{ssec:swapcurve}, the system $(-1)^n\omega_{g,n}^{(\overline r,s)}$ is the system of Bouchard--Eynard correlators of the swapped curve $C^\vee_{r,s}$, so it is a system for the pair $(y,x) = (z^{-\overline r},z^r)$. Consider the system of differentials $\widetilde \omega_{g,n} := \left( (-1)^n\,\omega_{g,n}^{(\overline r,s)} \right)^{\vee (y,x)} $ defined by universal $x-y$ duality. By \eqref{universalxydualityformula}, its $x-y$ dual is $\widetilde\omega_{g,n}^{\vee(x,y)} = (-1)^n\omega_{g,n}^{(\overline r,s)}$. Since $\omega_{g,n}^{(\overline r,s)}$ is KP integrable by assumption, so is $(-1)^n\omega_{g,n}^{(\overline r,s)}$, whose generating function is obtained by the substitution $\hbar\mapsto-\hbar$. Hence $\widetilde \omega_{g,n}$ is KP integrable by \cref{thm:ABDKSKP}. To find its Sato point, we apply \cref{thm:ABDKSKP_explicit}. The $\tau$-function that enters there is $Z_{o,w}[\widetilde\omega^{\vee(x,y)}]|_{\hbar\mapsto-\hbar} = Z_{o,w}[\omega^{(\overline r,s)}]$, since the sign $(-1)^n$ and the substitution $\hbar\mapsto-\hbar$ cancel, and its Sato point is $\mathbb W_{\overline r,s}$ by assumption. So the Sato point of $\widetilde \omega_{g,n}$ is $T[\mathbb  W_{\overline r,s}]$. Finally, \cref{cor:TonW} gives $T[\mathbb  W_{\overline r,s}] = \mathbb  W_{r,s}$, and hence the system $\widetilde \omega_{g,n}$ is KP integrable with Sato point $\mathbb  W_{r,s}$.

    \textit{Step 2: $\widetilde \omega_{g,n}$ is a system of correlators on $C_{r,s}$.} By definition, the $(0,1)$  correlator   $\widetilde \omega_{0,1} = y dx $, while the $(0,2)$  correlator is unchanged under $x-y$ duality: $\widetilde \omega_{0,2} = \frac{dz_1 dz_2}{(z_1-z_2)^2}$. Hence the unstable correlators $\widetilde \omega_{0,1}, \widetilde \omega_{0,2}$ match the spectral curve data $C_{r,s}$. Also by definition, the stable correlators $\widetilde \omega_{g,n}$ for $2g-2+n >0$, are symmetric meromorphic $n$-differentials on $\mathbb P^1_z$. From the explicit formula of the universal $x-y$ duality, it follows that $\widetilde \omega_{g,n}$ for $2g-2+n >0$ has only poles at the poles of $ \omega_{g,n}^{(\overline r,s)} $ and at special points (see \cite[Lemma 3.4]{ABDKS25}). In our setting, all those points are  at $z=0$. This means that all the stable $\widetilde \omega_{g,n}$  can have poles only at the points $z_i=0$ for $i \in [n]$.

    \textit{Step 3: Relation to Bouchard--Eynard topological recursion.} Since the system of correlators $\widetilde \omega_{g,n}$ on $C_{r,s}$ is KP integrable with Sato point $\mathbb W_{r,s}$, and the stable correlators only have poles  at the points $z_i=0$, \cref{thm:Wrsunique} gives
    \[
        \widetilde \omega_{g,n} = \omega_{g,n}^{(r,s)},
    \] 
  	i.e., they match the Bouchard--Eynard correlators on $C_{r,s}$. By Step 1, this means that the correlators $\omega_{g,n}^{(r,s)}$ are KP integrable with Sato point $\mathbb W_{r,s}$.
\end{proof}

Finally, we prove the main results of this paper.

\begin{theorem}\label{thm:KPandxyswap}
    Let $(r,s)$ be admissible, and consider the system of correlators $\left\{\omega_{g,n}^{(r,s)} \right\}_{g,n}$ defined by the Bouchard--Eynard topological recursion on the curve  $ C_{r,s}$.  Then,
    \begin{enumerate}
    	\item If $r>s$ or $r=s-1$, the $x-y$ duality relation holds:
        \[
       \left( \omega_{g,n}^{(r,s)} \right)^{\vee (x,y)}  =     (-1)^n\,\omega_{g,n}^{(\overline r,s)},
    	\] 
    	where $x = z^r$ and $y = z^{s-r}$;
        \item The system of correlators $\left\{\omega_{g,n}^{(r,s)} \right\}_{g,n}$ is KP integrable at $o$ with Sato point $\mathbb W_{r,s}$, and its $\tau$-function is a $\tau$-function of the $r$-KdV hierarchy.
    \end{enumerate}
\end{theorem}
\begin{proof}
    Consider the sequence given by $r = r_0 > r_1 > \cdots > r_k$, such that $r_{j+1} = r_j - s$ and $k $ is the smallest integer such that $r_k \leq s$. Due to admissibility, we have $r_k \equiv \pm 1 \mod s$, which implies that $r_k = 1$ or $s-1$. The idea of the proof is to use the $x-y$ duality multiple times so that we end up with the curve $C_{r_k,s}$.

    \textit{Base case.} Consider the curve $C_{r_k,s}$. If $r_k=1$, the stable   correlators are trivial, and hence KP integrable with Sato point $\mathbb W_{1,s}$, i.e., the basis vectors are given by $\{z^{i-1}\}$ for $i \geq 1$ (see \cref{rem:r1}). On the other hand, $s=r_k+1$ corresponds to Witten $r_k$-spin theory. Here $y=z$ is a M\"obius function of the global coordinate, so by \cite[Theorem 3.19]{ABDKS23b}, the correlators $\omega^{(r_k,s)}_{g,n}$ are KP integrable and their $x-y$ dual is trivial. In our normalisation this reads $\big(\omega_{g,n}^{(s-1,s)}\big)^{\vee(x,y)}=(-1)^n\omega_{g,n}^{(-1,s)}$, which is part (1) for $r=s-1$. Taking $\mu_i=\zeta^{i-1}$ in \cref{thm:ABDKSKP_explicit}, a direct computation identifies the $T[\zeta^{i-1}]$ with derivatives of the $r_k$-Airy integral. For $i\le r_k$ these are $\phi_i$, and for larger $i$ they lie in $\mathbb C(\!(\hbar)\!)[x]\langle\phi_1,\ldots,\phi_{r_k}\rangle$, so the Sato point is $\mathbb W_{r_k,s}$ by \cref{lem:basisforW}.

    \textit{Induction.} Assume that the system of correlators $\big\{\omega_{g,n}^{(r_j,s)} \big\}_{g,n}$ is KP integrable with Sato point $\mathbb W_{r_j,s}$. Then, by \cref{prop:induction}, the correlators $\omega_{g,n}^{(r_{j-1},s)}$ are KP integrable with Sato point $\mathbb W_{r_{j-1},s}$ and satisfy $x-y$ duality: 
    \[
       \omega_{g,n}^{(r_{j-1},s)} =   \left( (-1)^n\,\omega_{g,n}^{(r_j,s)} \right)^{\vee (y_{j-1},x_{j-1})},
    \] with $x_{j-1} = z^{r_{j-1}}$ and $y_{j-1} = z^{s-r_{j-1}}$. Repeating this process, we reach $j=1$, which almost gives the statement of the theorem: part (1) follows from the case $j=1$ by applying $\vee(x,y)$ to both sides and using \eqref{universalxydualityformula}, and for $r=s-1$ part (1) is the base case. The only missing part is the reduction to $r$-KdV from KP. This reduction holds since the point $\mathbb W_{r,s}$ is stable under multiplication by $x$ by \cref{lem:KS}.
\end{proof}

As a corollary of the above theorem, we can construct any system of correlators generated by Bouchard--Eynard topological recursion on an admissible curve $C_{r,s}$ by a sequence of $x-y$ duality transformations.
\begin{corollary}\label{cor:chain}
    Let $r=\pm1 + ms$, where we take the upper sign if $s=1$. Then $\omega_{g,n}^{(r,s)}$ is given by a chain of $m$ successive $x-y$ duality transformations starting from a trivial family $\omega_{g,n}^{(\pm1,s)}=0$ (for $2g-2+n >0$). In the $i$-th step one multiplies the correlators $\omega_{g,n}$ by $(-1)^n$ and then applies the $x-y$ duality formula with $(x_i,y_i)=(z^{\mp1-(i-1)s},z^{\pm1 +is})$. That is, each arrow below is the map $\omega_{g,n}\mapsto\big((-1)^n\omega_{g,n}\big)^{\vee(x_i,y_i)}$; in the first step the sign has no effect, since the stable correlators of the trivial family vanish:
    \begin{align}
        \omega_{g,n}^{(\pm1,s)}\overset{\text{$x-y$ duality}}{\underset{(x,y)=(z^{\mp1},z^{\pm1+s})}{\xrightarrow{\hspace*{1cm}}}}\omega_{g,n}^{(\pm1+s,s)}\overset{\text{$x-y$ duality}}{\underset{\substack{(x,y)\\=(z^{\mp1-s},z^{\pm1+2s})}}{\xrightarrow{\hspace*{1cm}}}}\quad 
        \ldots
        \quad \overset{\text{$x-y$ duality}}{\underset{\substack{(x,y)\\=(z^{\mp1-(m-1)s},z^{\pm1+ms})}}{\xrightarrow{\hspace*{1cm}}}}\omega_{g,n}^{(\pm1+ms,s)}.
    \end{align}
\end{corollary}

\printbibliography

\end{document}